\documentclass[aps,prx,twocolumn,superscriptaddress,amsmath,amssymb,floatfix,longbibliography]{revtex4-2}

\usepackage[normalem]{ulem}
\usepackage{float}
\usepackage{dsfont}
\usepackage{bbold}
\usepackage{xfrac}
\usepackage{graphicx}
\usepackage{dcolumn}
\usepackage{bm}
\usepackage{amsmath,amssymb}
\usepackage{xcolor}
\usepackage[colorlinks=true,linkcolor=blue,citecolor=blue,urlcolor=blue]{hyperref}
\usepackage{orcidlink}
\graphicspath{{paper_figures/}{figures/}}

\definecolor{BrightPurple}{RGB}{190,0,200}

\newcommand{\ii}{\mathrm{i}}
\newcommand{\dd}{\mathrm{d}}
\newcommand{\combG}{b_i}

\begin{document}

\title{Charge-neutral Collective Modes in Interacting Chern Bands}

\newcommand{\TUM}{Technical University of Munich, TUM School of Natural Sciences, Physics Department, 85748 Garching, Germany}
\newcommand{\MCQST}{Munich Center for Quantum Science and Technology (MCQST), Schellingstr. 4, 80799 M{\"u}nchen, Germany}
\newcommand{\Weizmann}{Department of Condensed Matter Physics, Weizmann Institute of Science, Rehovot, Israel 7610001}

\author{Timo Zacharias\,\orcidlink{0009-0004-6961-4542}}
\affiliation{\TUM}
\affiliation{\MCQST}
\author{Fabian Pichler\,\orcidlink{0009-0004-9909-9801}}
\affiliation{\TUM}
\affiliation{\MCQST}
\author{Xinlei Yue\,\orcidlink{0000-0002-4084-4617}}
\affiliation{\Weizmann}
\author{Ady Stern\,\orcidlink{0000-0002-9493-268X}}
\affiliation{\Weizmann}
\author{Michael Knap\,\orcidlink{0000-0002-7093-9502}}
\affiliation{\TUM}
\affiliation{\MCQST}

\date{\today}

\begin{abstract}
Fractional Chern insulators (FCIs) have been observed in moir\'e materials in proximity to superconducting and charge-ordered phases. 
In a parton description, these phases and the transitions between them arise naturally: writing the electron as a product of three partons, a $\nu=2/3$ FCI turns into a superconductor or a semion crystal when the Chern number of one of the partons changes. 
Here, we compute the full polarization tensor of such a parton mean-field theory on the triangular lattice, at all frequencies and momenta. 
We evaluate the density and bond-current kernels of each parton, integrate out the internal gauge fields on every bond with a lattice Ioffe--Larkin rule, and include residual density interactions in the random-phase approximation. 
The density response shows a magnetoroton-like mode in the FCI, critical particle--hole continua at topological phase transitions, and a gapless Goldstone mode in the superconductor.
Our theory furthermore predicts that fluctuations of the internal gauge fields on the lattice scale, which cannot be captured by a continuum theory, give rise to additional collective intra-cell modes in the spectrum.
\end{abstract}

\maketitle

\tableofcontents

\section{Introduction}
\label{sec:Introduction}

\begin{figure*}
    \centering
    \includegraphics[width=\textwidth]{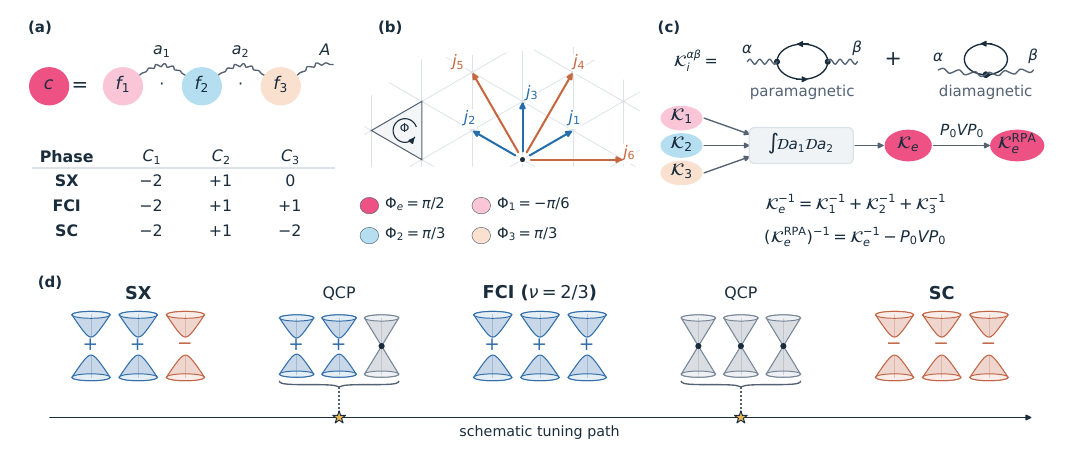}
    \caption{{\bf{Parton construction and lattice polarization tensor}}.
    (a) The electron is split into three partons, $c=f_1f_2f_3$, bound together by the internal gauge fields $a_1,a_2$ (wavy lines); the external electromagnetic probe field $A$ couples to $f_3$. The phase of matter is fixed by the parton Chern numbers (table), and only $C_3$ differs between the three phases of semion crystal (SX), fractional Chern insulator (FCI), and superconductor (SC).
    (b) Response basis: the density and the currents on the three nearest-neighbor ($j_1$--$j_3$) and three next-nearest-neighbor ($j_4$--$j_6$) bonds of a site. The partons see different background fluxes per triangle, which add up to the flux of the electrons, $\Phi_1+\Phi_2+\Phi_3=\Phi_e$.
    (c) Each parton kernel $\mathcal K_i$ consists of a paramagnetic bubble and a diamagnetic contact term. Integrating out $a_1,a_2$ at Gaussian order on every bond adds the inverse parton kernels (lattice Ioffe--Larkin rule), and the residual density interaction $V$ is included in the random-phase approximation.
    (d) Mechanism of the transitions: along the tuning path, Dirac cones of $f_3$ close and reopen with inverted mass. Each cone $i$ has a topological contribution of $s_i=\pm 1$ to $C_3=-\tfrac12+\tfrac12(s_1+s_2+s_3)$, so that inverting a single cone (towards the semion crystal) or all three (towards the superconductor) changes $C_3$ from $1$ to $0$ or to $-2$.}
    \label{fig:overview}
\end{figure*}

Fractional Chern insulators (FCIs) are lattice analogs of fractional quantum Hall (FQH) states~\cite{Tsui1982,Laughlin1983}, realized in partially filled Chern bands~\cite{S_rensen_2005,Hafezi2007,Kapit2010,Neupert2011,Sheng2011,Regnault2011,Tang2011,Sun2011,Qi2011}.
At zero magnetic field, FCIs have been observed in twisted bilayer MoTe$_2$~\cite{Cai2023,Zeng2023,Park2023,Xu2023} and rhombohedral multilayer graphene~\cite{Lu2024}, close to superconducting~\cite{Xu2025SC,Han2025} and charge-ordered phases~\cite{Lu2025EQAH,Liu2025TEC,zhou2026competingordersdrivenwigner,hadjri2026quantum}.
Theoretical work has proposed continuous transitions from FCIs into such phases that lie beyond the Landau paradigm~\cite{Chen1993,Wen1993,Wen2000,barkeshli2012,grover2013,Barkeshli2014,Lee2018,Ma2020,songDeconfinedCriticalitiesDualities2023,Song2024,Song_Interwind_2024,Lu2025,Pichler2025microscopic,wangEmergentBosonic2025,zhouChernSimonsmatterConformalField2025,shiNonAbelianTopologicalSuperconductivity2025}, and doping an FCI close to such a transition has been proposed to give rise to chiral superconductivity~\cite{divic_anyonsuperconductivity_2024,Shi2024,shi2025,Pichler2025microscopic,kuhlenkampRobustSuperconductivityDoping2025,chen_topological_2025,niuSimulatingTriangleHofstadterHubbard2025,Zhang2025,nosovAnyonSuperconductivityPlateau2025,shiAnyonDelocalizationTransitions2025,fan2026hiddenweakpairingsuperconductivitynoninteracting,shi2026superconductivitynonfermiliquidmetals,senthil2026fractionalizedmetalsdopedanyons, zhang2026colorsuperconductorsholonmetals, lotric2026phasesitinerantanyonslaughlins,wang2026topologicalsuperconductivityabelianfractional}.

The response of these phases to an external electromagnetic field is described by a single object, the polarization tensor $K^{\mu\nu}(\omega,\mathbf q)$.
At long wavelengths, it gives the optical conductivity, which can be measured in two-dimensional materials by terahertz spectroscopy~\cite{xu_electronic_2024,Chen2024THz,chen_terahertz_2025,pierce_imaging_2025,xu_plasmon_2026}, and the superfluid stiffness, which can be measured through the kinetic inductance~\cite{Tanaka2025}.
At finite momentum, its density component resolves the charge-neutral excitations, such as the magnetoroton of FQH states~\cite{GMP1986}, observed by inelastic light scattering~\cite{Pinczuk1993,Kukushkin2009,Liang2024}, and can be probed in moir\'e materials with the quantum twisting microscope~\cite{Inbar2023,Birkbeck2025,Peri2024,Pichler2024, xiao2024QTM, wei2025QTM}.
How the polarization tensor changes across a transition out of the FCI is therefore directly accessible in experiments.
Theory has so far covered two separate limits.
Near the critical points, a continuum theory of Dirac fermions coupled to internal gauge fields predicts universal values of the Hall and longitudinal conductivities~\cite{Wen1993,Chen1993,Lee2018,Song2024,Yue_2026}, but only at long wavelengths.
Collective modes of FCIs at finite momentum have been computed numerically in finite systems~\cite{Long2026,Shen2026,Long_2026,Paul_2026,Goncalves2026charge} and with analytic methods~\cite{Wu2016,kousa2026,emanuel2026,Goncalves2026magnon}, but topological phase transitions are difficult to capture due to finite size limitations.
A framework that gives the full polarization tensor of a microscopic model at all frequencies and momenta, across the transitions, and that reproduces the universal values at the critical points, has been lacking.

In this work, we provide such a framework, based on a parton description of the electrons~\cite{Jain1989,Wen1999, Lee2018, Ma2020, Song2024}.
We consider spinless electrons on the triangular lattice at filling $\nu=2/3$ of the lowest Chern band and write the electron as a product of three fermionic partons, $c=f_1f_2f_3$, which are bound together by two internal $U(1)$ gauge fields [Fig.~\ref{fig:overview}(a)].
Changing the Chern number of $f_3$ alone connects the FCI to a superconductor (SC)~\cite{songDeconfinedCriticalitiesDualities2023, Pichler2025microscopic} as well as to a charge-ordered state with electrically neutral, semion topological order, which we refer to as a semion crystal (SX)~\cite{Song2024,Song_Interwind_2024,Pichler2025microscopic}.
We compute the polarization kernel of each parton on the lattice, integrate out the internal gauge fields at Gaussian order through a lattice Ioffe--Larkin rule~\cite{IoffeLarkin1989,LeeNagaosa1992}, and include residual density interactions in the random-phase approximation.
In contrast to the continuum theory, this keeps the full parton bands and the lattice structure of the internal gauge fields, which live on the bonds of the lattice [Fig.~\ref{fig:overview}(b,c)].
The parton bands determine the particle--hole continua and the collective modes at all momenta.
On the bonds, the internal gauge fields have, in addition to the smooth configurations of the continuum theory, intra-cell configurations, i.e., loop fluxes that redistribute the flux within the unit cell.

At long wavelengths, our lattice calculation reproduces the continuum theory.
For example, at the critical point the Hall conductivity turns from its FCI value $\sigma_H=\tfrac23\,e^2/h$ to the predicted value of the continuum Dirac theory~\cite{Yue_2026}.
Considering the density response at finite momentum we are able to determine which aspects the continuum theory does not capture.
The FCI hosts a magnetoroton-like collective mode with a minimum at the $K$ point, which softens with increasing residual interaction towards the $\sqrt3\times\sqrt3$ density wave when transitioning into the SX. 
By contrast, when transitioning from the FCI to the SC a linearly dispersing Goldstone mode arises due to the global phase coherence of the SC.
The intra-cell configurations add weak branches below the parton continua to the spectrum, and in the electromagnetic response, they modify the nonuniversal parts. For instance, they produce a chiral resonance in the optical conductivity near the FCI--SC transition.
These features are measurable by terahertz spectroscopy, kinetic-inductance measurements and the quantum twisting microscope.

In Sec.~\ref{sec:PhysPicture}, we introduce the physical picture and summarize the results.
Section~\ref{sec:Response} introduces the model and the response in bond space, and Sec.~\ref{sec:Partons} the parton construction and the lattice Ioffe--Larkin rule.
Sections~\ref{sec:FCI-SX} and~\ref{sec:FCI-SC} discuss the transitions from the FCI into the SX and the SC, and Sec.~\ref{sec:Outlook} closes with a discussion and an outlook.
Technical details, the stability analysis, the continuum theory and the gauge modes are given in the Appendices.

\section{Physical Picture and Summary of Results}
\label{sec:PhysPicture}
We consider an interacting spinless electron system on the triangular lattice at $\Phi_e=\pi/2$ flux per triangle and at fractional filling $\nu=2/3$ of the lower of its two Chern bands, which is coupled to an external electromagnetic gauge field $A_\mu$ via the Peierls substitution; Eq.~\eqref{eq:PeierlsSubstitution}. We want to compute its linear response kernel with respect to $A_\mu$, called the polarization tensor $K_e^{\mu\nu}(\omega,\mathbf q)$.

At mean-field level, we describe this system in terms of three parton species, $c=f_1f_2f_3$, that live in quadratic Hofstadter models at fluxes $\Phi_1=-\pi/6$ and $\Phi_2=\Phi_3=\pi/3$ per triangle, so that each species populates an integer number of its Chern bands, i.e., each species $i$ has a well-defined total Chern number $C_i$. These parton Chern numbers $C_i$ set the topological order of the system. The parton Hamiltonians contain the electron interaction only at this mean-field level, i.e., through its average. The decomposition $c=f_1f_2f_3$ introduces a local $U(1)\times U(1)$ phase freedom, $f_1\to e^{\ii\phi_1}f_1$, $f_2\to e^{\ii(\phi_2-\phi_1)}f_2$, $f_3\to e^{-\ii\phi_2}f_3$, with local phase functions $\phi_1$ and $\phi_2$. Therefore, after putting the partons into decoupled mean-field Hofstadter models, they are still coupled to each other via the corresponding internal gauge fields $a_1$ and $a_2$, whose spatial components are defined on the bonds of the triangular lattice and whose temporal components are defined on its sites. In addition, the electron $c=f_1f_2f_3$ is coupled to the electromagnetic field $A_\mu$ via the electric parton charges $q_i$, which we choose as $q_1=q_2=0$ and $q_3=1$~[Fig.~\ref{fig:overview}(a)]. Overall, parton species $i$ couples to a combined $U(1)$ gauge field $\combG$ on the sites and bonds, defined by
\begin{equation}
    b_1=a_1,\qquad b_2=a_2-a_1,\qquad b_3=A-a_2 .
    \label{eq:fields}
\end{equation}

Each parton responds to its field $b_i$ with its own polarization tensor $K_i$, which we compute exactly within the quadratic parton models. The internal gauge fields bind the partons together, so that they carry the same density and current as the electrons. This turns the parton responses into the electron response through the Ioffe--Larkin rule, $K_e^{-1}=\sum_iK_i^{-1}$ [Eq.~\eqref{eq:LatticeIoffeLarkin}]. Because the internal gauge fields on the lattice live on bonds, we apply this rule in the bond space~[Fig.~\ref{fig:overview}(b)], spanned by the different bonds per site (Sec.~\ref{sec:PolTensorBondSpace}). The Ioffe--Larkin rule follows from treating the fluctuations of the internal gauge fields around the parton mean-field state at Gaussian order. On top of that, we account for density--density fluctuations and add the residual density interaction in the random-phase approximation (Sec.~\ref{sec:DensityRPA}) [Fig.~\ref{fig:overview}(c)]. 

The parton kernels $K_i$ contain the physics of the internal gauge fields on two scales. At long wavelengths and low energies, each $K_i$ reduces to a Chern--Simons term with coefficient $C_i$ for its field $\combG$, plus non-topological Maxwell terms set by the polarizability $\alpha_i$ and the orbital magnetic susceptibility $\chi_i$ of species $i$. From this limit follow the low-energy, long-wavelength theories of the phases, which we discuss below. On the scale of the lattice, however, the internal gauge fields have more degrees of freedom than this continuum description~\cite{Sun_2015}. Their bond phases can also redistribute the flux within the unit cell, e.g., as opposite loop fluxes in neighboring triangles, which a smooth continuum field cannot produce. We refer to their collective modes as intra-cell gauge modes (Sec.~\ref{sec:FCI-SX}). Since the internal gauge fields have no dynamics of their own, their entire action is inherited from the partons: it measures how strongly the partons prefer their mean-field fluxes $\Phi_i$. As long as the intra-cell modes are gapped, the mean-field state is stable. When one of them becomes soft, the fluxes rearrange into a pattern of loop fluxes. In this work, we consider states in which all intra-cell modes are gapped (Appendix~\ref{app:stability}), and they appear as sharp branches in the spectra.

The different phases of the parton system are captured by tuning the Chern number of $f_3$: with $C_1=-2$ and $C_2=+1$ fixed, the electrons form the FCI for $C_3=+1$, the SX for $C_3=0$ and the SC for $C_3=-2$ [Fig.~\ref{fig:overview}(a)]. A transition between them requires the gap of $f_3$ to close. The gap closes at isolated points, described by massive Dirac fermions of mass $m$, with $m$ changing sign at a transition~\cite{Yue_2026,barkeshli2012,Barkeshli2014}. Hence, for $f_3$, each closing Dirac cone changes $C_3$ by one [Fig.~\ref{fig:overview}(d)]. In the translation-invariant lattice, three Dirac cones close at the same time, so that $C_3$ changes by $3$ and the FCI turns directly into the SC. If translations are broken, e.g., by a staggered potential, the cones split, and a single Dirac cone connects the FCI to the SX. At both critical points, the massless Dirac cones of $f_3$ couple to the internal gauge fields and to the gapped partons. At Gaussian order, this continuum theory predicts universal, frequency-independent values of the longitudinal and Hall conductivities~\cite{Chen1993,Lee2018,Yue_2026}, which our lattice calculation reproduces to within a few percent (Figs.~\ref{fig:FCI-SX_transport} and~\ref{fig:FCI-SC_transport}). The continuum theory is, however, restricted to long wavelengths and to the vicinity of the critical points, whereas the lattice calculation gives the full spectrum at all momenta.

To  characterize the three different phases, we write down their low $(\omega,\mathbf q)$ theories and derive some key properties, which we contrast with our lattice calculations. In the long-wavelength limit of the parton kernels, writing it in terms of $a_1$ and $a_2$, all three phases are described by
\begin{equation}
    \begin{aligned}
        \mathcal L=\sum_{i=1}^{3}&\frac{C_i}{4\pi}\,b_i\dd b_i 
        =\frac{1}{4\pi}\Big[-(a_1+a_2)\,\dd(a_1+a_2)\\
        &+(2+C_3)\,a_2\dd a_2
        -2C_3\,A\,\dd a_2+C_3\,A\,\dd A\Big], 
    \end{aligned}
    \label{eq:lowqETheory}
\end{equation}
with $b\,\dd b\equiv\epsilon^{\mu\nu\lambda}b_\mu\partial_\nu b_\lambda$. In all three phases, the combined gauge field $a_1+a_2$ has a Chern--Simons term of level $-1$, like a filled Chern band with $C=-1$ that is decoupled from $A$: it is gapped and has charge-neutral IQH order, i.e., only contributes a chiral edge mode. The phases then differ in the sector of $a_2$.

In the FCI phase, for $C_3=+1$, $a_2$ has a Chern--Simons term with coefficient $3$. Integrating out $a_1$ and $a_2$ yields
\begin{equation}
    \mathcal L_{\rm FCI}=\frac{2}{3}\,\frac{1}{4\pi}\,A\,\dd A ,
    \label{eq:FCI_lowqE}
\end{equation}
i.e., a Hall conductivity $\sigma_H=\big(\sum_iC_i^{-1}\big)^{-1}e^2/h=\tfrac23\,e^2/h$, which our lattice calculation reproduces (Sec.~\ref{sec:FCI-SX}). The longitudinal conductivity vanishes as the FCI is an insulator. Beyond long wavelengths and low energies, the universal neutral excitation of FQH states is a magnetoroton, a collective mode with a minimum at finite momentum~\cite{GMP1986}. In the continuum, the position of the minimum is set by the electron density, and its softening signals the instability towards a Wigner crystal. In an FCI, a similar mechanism is expected, i.e., the minimum signals an instability towards a charge density wave, but the underlying lattice structure imposes an additional constraint on its wave vector. At $\nu=2/3$ on the triangular lattice, i.e., at a density of $1/3$ per site, the electrons can form a charge density wave by occupying every third site. This $\sqrt3\times\sqrt3$ order has its ordering vector at the $K$ point of the Brillouin zone, which is also where we find the minimum of the collective mode of the FCI (Secs.~\ref{sec:FCI-SX} and~\ref{sec:FCI-SC}). The Ioffe--Larkin calculation alone already puts most of the weight close to $K$, but it is the residual interaction $V$ that pulls the minimum down until it becomes gapless at the critical point, as expected, since a strong repulsion favors charge order. Below the parton continua, the intra-cell gauge modes add weak, sharp branches that gain weight with increasing $V$. 

In our description the charge-ordered phase has topological order and is the SX~\cite{Song2024,Song_Interwind_2024,Pichler2025microscopic}. As explained above, the FCI--SX transition requires a translation-breaking staggered potential on $f_3$, which leads to a nonuniform density and allows $C_3=0$. For $C_3=0$, the internal gauge fields decouple from the external field $A$ at long wavelengths and Eq.~\eqref{eq:lowqETheory} becomes
\begin{equation}
    \mathcal L_{\rm SX}=\frac{1}{4\pi}\Big[-(a_1+a_2)\,\dd(a_1+a_2)+2\,a_2\dd a_2\Big].
    \label{eq:SX_lowqE}
\end{equation} 
The Hall response vanishes and no other conductivity takes a universal value. The internal sector nevertheless describes the topological order of a charge-neutral bosonic $\nu=1/2$ Laughlin state (semion topological order), which does not respond to electromagnetic driving, but contributes to the thermal Hall response~\cite{kalmeyer87, Song2024}. At the transition, the spectrum contains gapless continua of particle--hole excitations of the single critical cone at both $\Gamma$ and $K$, since the staggered potential connects the primitive momenta $\mathbf q$ and $\mathbf q+K$ (Sec.~\ref{sec:FCI-SX}, Fig.~\ref{fig:FCI-SX_spectra}). Deep in the SX, all bands are gapped again, and the spectrum shows no universal features apart from a sharp, magnetoroton-like minimum at $K$ that develops with increasing $V$. The intra-cell gauge modes appear here in the electromagnetic response: they make the Hall resistivity of the SX drift away from its continuum value.

We also drive the FCI into the SC by changing $C_3$ from $+1$ to $-2$. At the transition, three Dirac cones of $f_3$ close simultaneously. In the spectrum, particle--hole pairs within each critical cone form a V-shaped continuum at $\Gamma$, and pairs between different cones are gapless at $K$ (Sec.~\ref{sec:FCI-SC}, Fig.~\ref{fig:FCI-SC_spectra}). For $C_3=-2$, the Chern--Simons self-term of $a_2$ in Eq.~\eqref{eq:lowqETheory} vanishes, so that its leading term in $\omega$ and $\mathbf q$ is a Maxwell term. Retaining the Maxwell terms of all three partons gives
\begin{equation}
    \begin{aligned}
        \mathcal L_{\rm SC}
        &=\frac{1}{4\pi}\Big[-(a_1+a_2)\,\dd(a_1+a_2)
            +4\,A\,\dd a_2-2\,A\,\dd A\Big]\\
        &\quad+\frac{1}{4\pi}\sum_{i=1}^{3}
            \Big[\alpha_i\,\mathbf e_i^2-\chi_i\,\beta_i^2\Big]
            +\dots .
    \end{aligned}
    \label{eq:SC_lowqE}
\end{equation}
Here $\mathbf e_i=-\nabla(b_i)_0-\partial_t\mathbf b_i$ and $\beta_i=(\nabla\times\mathbf b_i)_z$ are the electric field and flux density of $b_i$, and the dots denote terms of the parton actions with higher derivatives. The term $-2A\,\dd A$ gives a direct contribution of $-2$ to the Hall conductivity. 
However, since $a_2$ is gapless, the probe-dependent Maxwell terms and higher-derivative terms in the internal action can contribute to the Hall response at the same order once the internal gauge fields are integrated out. The resulting $\sigma_H$ is therefore not quantized and depends on microscopic details.

To derive the leading superconducting response, we integrate out the gapped combination $a_1+a_2$ and find
\begin{equation}
    \mathcal L_{\mathrm{sf}}
    =\frac{1}{4\pi}\Big[4A\,\dd a_2
        +\alpha\,\mathbf e^2-\chi\,\beta^2\Big],
\end{equation} 
where $\alpha=\alpha_1+4\alpha_2+\alpha_3$, $\chi=\chi_1+4\chi_2+\chi_3$, $\mathbf e=-\nabla(a_2)_0-\partial_t\mathbf a_2$, and $\beta=(\nabla\times\mathbf a_2)_z$. The mixed term gives the leading superconducting charge and current densities,
\begin{equation}
    \rho_{\mathrm{sf}}=\frac{2}{2\pi}\,\beta,\qquad
    \mathbf J_{\mathrm{sf}}
    =-\frac{2}{2\pi}\,\hat{\mathbf z}\times\mathbf e,
    \label{eq:SC_current}
\end{equation}
so that one flux quantum of $a_2$ carries electric charge $2$ at zero probe. Varying $\mathcal L_{\mathrm{sf}}$ with respect to $a_2$ and using Faraday's law gives
\begin{equation}
    \begin{aligned}
        \partial_t\beta+(\nabla\times\mathbf e)_z &= 0,\\
        \alpha\,\nabla\cdot\mathbf e &= 2B,\\
        \alpha\,\partial_t\mathbf e
        &=\chi\,\nabla\times(\beta\hat{\mathbf z})
          +2\,\hat{\mathbf z}\times\mathbf E.
    \end{aligned}
    \label{eq:SC_EOM}
\end{equation}
The electric field $\mathbf E$ and magnetic field $B$ of the probe act as sources in Eq.~\eqref{eq:SC_EOM}. Three properties of the SC follow directly. First, for a static transverse probe, $B=(\nabla\times\mathbf A_T)_z$ induces a longitudinal field $\mathbf e$ through Gauss's law. Equation~\eqref{eq:SC_current} then gives the London equation $\mathbf J_{\mathrm{sf}}=-\rho_s\mathbf A_T$, with $\rho_s\sim 1/\alpha$ [Eq.~\eqref{eq:res:stiffnessDirac}]. 
Equivalently, the static transverse response stays finite, $K^T(0,\mathbf q\to0)=\rho_s$ [Eq.~\eqref{eq:res:stiffness} and Fig.~\ref{fig:FCI-SC_stiffness}]. Second, for a uniform electric field, the last equation in Eq.~\eqref{eq:SC_EOM} gives $\partial_t\mathbf J_{\mathrm{sf}}=\rho_s\mathbf E$ with the same stiffness. This yields a Drude peak $\sigma_L\simeq\ii\rho_s/z$ with weight $\rho_s$. Third, without a probe, the first and last equations in \eqref{eq:SC_EOM} give $\partial_t^2\beta=(\chi/\alpha)\nabla^2 \beta$, i.e., a single mode with linear dispersion $\omega=\sqrt{\chi/\alpha}|\mathbf q|$. By Eq.~\eqref{eq:SC_current}, this oscillation of the flux of $a_2$ is an oscillation of the charge density of a condensate of charge 2, i.e., the Goldstone mode of the SC, and it therefore appears in the density response. The low-energy theory only describes it at small momenta. In our calculation, the Goldstone mode is clearly visible in the density response well beyond this regime: it starts linearly from $\omega=0$ at $\Gamma$, stays a sharp branch below the parton continua up to finite momenta (Fig.~\ref{fig:FCI-SC_spectra}). The other internal field combination, $a_1+a_2$, has no fractional excitations and contributes only a chiral edge mode, so the SC is a chiral superconductor without intrinsic topological order. The Hall response is no longer fixed by the Chern numbers. In our calculation, $\sigma_H$ accordingly drops from $2/3$ to small, nonquantized values, and $\rho_s$ rises linearly from the transition as $8|m|$, with the Dirac mass $m$ of the critical cones (Figs.~\ref{fig:FCI-SC_transport} and~\ref{fig:FCI-SC_stiffness}).

\section{Model and Bond Space}
\label{sec:Response}

Our goal is to predict the polarization tensor of fractionalized phases in an interacting lattice model at arbitrary frequency and momentum. In this section, we introduce the model (Sec.~\ref{sec:Model}) and formulate its response in a basis of the temporal source and the six bond sources of each site (Sec.~\ref{sec:PolTensorBondSpace}). This bond-space formulation is the basis of the parton theory of Sec.~\ref{sec:Partons}, where the internal gauge fields live on the same bonds.

\subsection{Model}
\label{sec:Model}

We consider spinless electrons on the triangular lattice, described by the extended Hubbard--Hofstadter Hamiltonian
\begin{equation}
    \label{eq:electron_hamiltonian}
    H_{\mathrm e}=
    \sum_{\mathbf r}\sum_{a=1}^{6}
    \left[
        t^{\mathrm e}_{\mathbf r a}
        c^\dagger_{\mathbf r}c_{\mathbf r+\boldsymbol\Delta_a}
        +\mathrm{H.c.}
    \right]
    +
    V_{\mathrm{NN}}
    \sum_{\langle\mathbf r,\mathbf r'\rangle}
    n_{\mathbf r}n_{\mathbf r'}.
\end{equation}
Here, $\mathbf r$ labels the lattice sites, $n_{\mathbf r}=c^\dagger_{\mathbf r}c_{\mathbf r}$, and $\boldsymbol\Delta_a$ runs over three nearest-neighbor (NN) and three next-nearest-neighbor (NNN) bond vectors, with the reverse hoppings included through the Hermitian conjugate [Fig.~\ref{fig:overview}(b)]. The phases of $t^{\mathrm e}_{\mathbf ra}$ implement a flux $\Phi_e=\pi/2$ through every elementary triangle, and $V_{\mathrm{NN}}$ is a NN repulsion. At a density of $1/3$ electron per site, the lowest Hofstadter band is filled to $\nu=2/3$.
Our model should be understood as a simple and controlled setting to study fractionalized states and transitions between strongly correlated phases, with a possible experimental realization in moir\'e heterostructures~\cite{Kuhlenkamp24, beach2026electrically}. Previous theoretical studies have highlighted a variety of topological phases that can be stabilized in Hubbard--Hofstadter models on the triangular lattice, ranging from chiral spin liquids, semion crystals and FCIs to topological superconductivity~\cite{Kuhlenkamp24,Divic24,divic_anyonsuperconductivity_2024,Pichler2025microscopic,kuhlenkampRobustSuperconductivityDoping2025,Gallegos_2026, chen_topological_2025, niuSimulatingTriangleHofstadterHubbard2025, roth2026largescaleneuralquantum}. We use $e=\hbar=1$ throughout, but quote conductivities in units of $e^2/h$ and resistivities in units of $h/e^2$.

\subsection{Polarization Tensor in Bond Space}
\label{sec:PolTensorBondSpace}

We couple the electrons of Eq.~\eqref{eq:electron_hamiltonian} to an external electromagnetic probe $A_\mu=(A_0,\mathbf A)$: the scalar potential $A_0$ couples to the site densities, and the vector potential $\mathbf A$ enters through the Peierls substitution
\begin{equation}
    \label{eq:PeierlsSubstitution}
    \begin{aligned}
        t^{\mathrm e}_{\mathbf r a}
        &\longrightarrow
        t^{\mathrm e}_{\mathbf r a}e^{\ii\vartheta_a(t,\mathbf r)},\\
        \vartheta_a(t,\mathbf r)
        &\equiv
        \int_0^1\dd s\,
        \boldsymbol\Delta_a\cdot
        \mathbf A(t,\mathbf r+s\boldsymbol\Delta_a).
    \end{aligned}
\end{equation}
What we want to compute is how the charge density $J^0$ and the current $\mathbf J$ respond to this probe. To linear order, this response defines the polarization tensor,
\begin{equation}
    \label{eq:DefPolTensorAsLinResp}
    \delta_A\left\langle J^\mu(\omega,\mathbf k)\right\rangle=
    -K_R^{\mu\nu}(\omega,\mathbf k)
    A_\nu(\omega,\mathbf k)
    +\mathcal O(A^2),
\end{equation}
where $\delta_A$ is the change relative to equilibrium, repeated indices are summed, and $R$ denotes the retarded response at $\omega+\ii\eta$ with $\eta\to0^+$. Since charge is conserved, $K_R$ obeys Ward identities, which we use throughout (Appendix~\ref{app:Ward}).

The Peierls substitution shows that on the lattice the electrons do not feel the Cartesian field itself, but only the phases $\vartheta_a$ it imprints on the bonds, together with $A_0$ on the sites. Assigning three NN and three NNN bonds to each site, so that every bond is counted once [Fig.~\ref{fig:overview}(b)], the probe enters through seven sources per site,
\begin{equation}
    \label{eq:bondSources}
    \vartheta_\alpha=(A_0,\vartheta_1,\ldots,\vartheta_6)_\alpha,\qquad\alpha=0,1,\ldots,6.
\end{equation}
We treat them as independent, compute the response in this temporal-plus-bond space, and obtain the Cartesian tensor $K_R$ from it only at the end. Bond space is also the natural basis for the parton theory of Sec.~\ref{sec:Partons}, whose internal gauge fields live on the same sites and bonds. The indices $\alpha,\beta,\ldots$ refer to bond space, and $\mu,\nu=0,x,y$ to Cartesian components.

To compute the kernels, we use imaginary time, $\tau=\ii t$, with the Matsubara action
\begin{equation}
    \label{eq:electronMatsubaraAction}
    S^\text{Ma}[\vartheta,\bar\psi,\psi]
    =
    \int_0^\beta\dd\tau\,
    \left[
    \sum_{\mathbf r}
    \bar\psi_{\mathbf r}(\partial_\tau-A_0)\psi_{\mathbf r}
    +H_{\mathrm e}[\vartheta,\bar\psi,\psi]
    \right],
\end{equation}
where $\bar\psi_{\mathbf r},\psi_{\mathbf r}$ are the Grassmann variables of $c^\dagger_{\mathbf r},c_{\mathbf r}$, and bosonic Matsubara frequencies $\nu_n=2\pi n/\beta$. The bond-space currents are $\mathcal J^\alpha=-\delta S^\text{Ma}/\delta\vartheta_\alpha$, i.e., $\mathcal J^0=n$ and $\mathcal J^a=-\partial H_{\mathrm e}/\partial\vartheta_a$. We use calligraphic symbols for bond-space variables throughout. Integrating out the electrons defines the effective action $\Gamma[\vartheta]$ through $\int\mathcal D[\bar\psi,\psi]\,e^{-S^\text{Ma}}\equiv e^{-\Gamma[\vartheta]}$, whose quadratic coefficient is the bond-space kernel,
\begin{equation}
    \label{eq:MatsFormPolDef}
    \mathcal K^{\alpha\beta}(k)
    =
    \left.
    \frac{\delta^2\Gamma[\vartheta]}
    {\delta\vartheta_\alpha(-k)\,
     \delta\vartheta_\beta(k)}
    \right|_{\vartheta=0},
    \qquad k\equiv(\ii\nu_n,\mathbf k).
\end{equation}

For a Cartesian probe, the bond sources follow from Eq.~\eqref{eq:PeierlsSubstitution}. For a plane wave $\mathbf A(\mathbf x)\propto e^{\ii\mathbf k\cdot\mathbf x}$, with Fourier components of fields on lattice sites and bond origins normalized per primitive site, the Peierls line integral gives
\begin{equation}
    \label{eq:FourierPeierlsEmbedding}
    \vartheta_a(k)=\sum_{j=x,y}\Delta_{a,j}\int_0^1\dd s\,e^{\ii s\mathbf k\cdot\boldsymbol\Delta_a}A_j(k),
\end{equation}
so that $\vartheta_\alpha(k)=E_{\alpha\mu}(\mathbf k)A_\mu(k)$ with the $7\times3$ embedding matrix
\begin{equation}
    \label{eq:ExplicitSourceEmbedding}
    \begin{aligned}
        &E_{00}=1,\qquad E_{0j}=E_{a0}=0,\\
        &E_{aj}(\mathbf k)
        =\Delta_{a,j}\frac{e^{\ii x_a}-1}{\ii x_a}=\Delta_{a,j}e^{\ii x_a/2}
        \operatorname{sinc}\!\left(\frac{x_a}{2}\right),
    \end{aligned}
\end{equation}
where $x_a=\mathbf k\cdot\boldsymbol\Delta_a$ and $\operatorname{sinc}(x)=\sin(x)/x$, continued to $x_a=0$. $E$ is frequency independent because the Peierls coupling is instantaneous, and it satisfies $E_{aj}(\mathbf 0)=\Delta_{a,j}$ and $E(-\mathbf k)=E(\mathbf k)^*$. Since the probe enters only through $\vartheta=EA$, the effective action of the Cartesian probe is $\Gamma[EA]$, and its quadratic coefficient defines the Cartesian kernel. Because $E$ is linear in $A$ and $E(-\mathbf k)=E(\mathbf k)^*$, it follows directly from the bond-space kernel,
\begin{equation}
    \label{eq:CartesianResponseFromBondResponse}
    K^{\mu\nu}(k)
    =\left.\frac{\delta^2\Gamma[EA]}{\delta A_\mu(-k)\,\delta A_\nu(k)}\right|_{A=0}
    =\big[E(\mathbf k)^\dagger\mathcal K(k)E(\mathbf k)\big]^{\mu\nu}.
\end{equation}
In the same way, the Cartesian currents are $J=E^\dagger\mathcal J$. Both kernels are continued to real frequencies as
\begin{equation}
    \label{eq:MatsubaraToRetardedKernel}
    \mathcal K_{R}(\omega+\ii\eta,\mathbf k)=\left[\mathcal K(\ii\nu_n,\mathbf k)
    \right]_{\ii\nu_n\rightarrow \omega+\ii\eta},
\end{equation}
and likewise for $K$. Since $E$ does not depend on frequency, Eq.~\eqref{eq:CartesianResponseFromBondResponse} holds for the retarded kernels as well, $K_R=E^\dagger\mathcal K_RE$, and $K_R$ is the polarization tensor of Eq.~\eqref{eq:DefPolTensorAsLinResp}. The same continuation applies to each parton kernel and to their Ioffe--Larkin composition.

We are interested in the following observables, extracted from $K_R^{\mu\nu}(\omega,\mathbf q)$. The density-density response function
\begin{equation}
    \label{eq:res:spectralFunction}
    \mathcal C(\omega,\mathbf q)=-\frac1\pi\operatorname{Im}K_R^{00}(\omega,\mathbf q)
\end{equation}
is positive and resolves the charge-neutral excitations at momentum $\mathbf q$, i.e., particle--hole continua as well as collective modes such as the magnetoroton of FQH states~\cite{GMP1986}. The conductivity and the resistivity follow from the $\mathbf q=0$ response. In temporal gauge, the electric field is $\mathbf E=\ii\omega\mathbf A$, so that Eq.~\eqref{eq:DefPolTensorAsLinResp} gives the optical conductivity
\begin{equation}
    \label{eq:res:sigma}
    \sigma^{ij}(\omega)=\frac{\ii}{z}\,K_R^{ij}(z,\mathbf 0),\qquad z=\omega+\ii\eta.
\end{equation}
Due to the sixfold rotation symmetry of the lattice, it has the form $\sigma=\sigma_L\mathbb 1+\sigma_H\epsilon$ with $\epsilon=\left(\begin{smallmatrix}0&1\\-1&0\end{smallmatrix}\right)$, and the resistivity is $\rho=\sigma^{-1}$.

\section{Collective Response of Fractional Phases}
\label{sec:Partons}

For weakly interacting electrons, the polarization tensor of Sec.~\ref{sec:Response} could be computed perturbatively. The FCI and its neighboring phases, however, are strongly correlated: their ground states are topologically ordered, and their charge-neutral excitations, such as the magnetoroton, are collective modes of the correlated state rather than particle--hole excitations of electronic bands. We therefore need a description that captures these phases and their collective response within one framework, at all frequencies and momenta, and across the transitions between them.

Parton constructions provide such a description~\cite{Jain1989,Wen1999}. Writing the electron as a product of partons that each fill Chern bands of their own turns the FCI and its neighbors into mean-field states of free fermionic partons, and the transitions between them into band transitions of a single parton. The partons are bound together by internal gauge fields, and integrating these out at Gaussian order leads to the Ioffe--Larkin rule~\cite{IoffeLarkin1989,LeeNagaosa1992}, which gives the topological response together with the collective modes of the gauge fields. The fluctuating part of the electron interaction, which the mean-field theory leaves out, we consider in the random-phase approximation (RPA). In the following, we formulate these steps in the bond space of Sec.~\ref{sec:PolTensorBondSpace}: the parton mean-field theory (Sec.~\ref{sec:PartonConstruction}), the polarization kernels of the individual partons (Sec.~\ref{sec:PartonKernels}), their composition into the electronic response with the lattice Ioffe--Larkin rule (Sec.~\ref{sec:PartonIL}), and the RPA (Sec.~\ref{sec:DensityRPA}).

\subsection{Parton Mean-Field Theory}
\label{sec:PartonConstruction}
\label{sec:Ansatz}

For strongly correlated electrons, $\Gamma[\vartheta]$ cannot be obtained exactly. We therefore write the electron operator as a product of three fermionic partons~\cite{Jain1989,Wen1999},
\begin{equation}
    \label{eq:PartonDecomposition}
    c_{\mathbf r}=f_{1\mathbf r}f_{2\mathbf r}f_{3\mathbf r},
\end{equation}
which enlarges the Hilbert space. The physical states are selected by the constraint
\begin{equation}
    \label{eq:PartonPhysConstraint}
    n_{1\mathbf r}=n_{2\mathbf r}=n_{3\mathbf r}=n_{\mathbf r},
\end{equation}
which we enforce on average, i.e., at the level of the Gaussian theory. We assign electromagnetic charges $q_i$ to the parton species $i$, which sum to the electron charge, $q_1+q_2+q_3=1$, and choose $(q_1,q_2,q_3)=(0,0,1)$. The decomposition is invariant under local $U(1)\times U(1)$ transformations. After substituting $c=f_1f_2f_3$ into Eq.~\eqref{eq:electron_hamiltonian} and decoupling the interaction at the mean-field level, the partons are no longer coupled to each other, and the redundancy is carried by the internal gauge fields $a^\ell_\alpha$, $\ell=1,2$, which enter as the phase fluctuations of the mean-field hoppings. Their temporal components live on sites and act as Lagrange multipliers for the constraint Eq.~\eqref{eq:PartonPhysConstraint}, while their spatial components live on the six bonds of each site. We encode their coupling to the partons in the charge matrix
\begin{equation}
    \label{eq:InternalChargeMatrix}
    \mathsf Q=
    \begin{pmatrix}
        1& 0\\
        -1& 1\\
        0&-1
    \end{pmatrix},
    \qquad\sum_{i=1}^3\mathsf Q_{i\ell}=0,
\end{equation}
so that parton species $i$ experiences the combined source field
\begin{equation}
    \label{eq:combined_parton_field}
    b_{i\alpha}
    =q_i\vartheta_\alpha
    +\sum_{\ell=1}^{2}\mathsf Q_{i\ell}a_{\ell\alpha},
    \qquad \alpha=0,1,\ldots,6,
\end{equation}
where the external contribution $\vartheta_\alpha$ follows from the Cartesian source through Eq.~\eqref{eq:ExplicitSourceEmbedding}. The combined fields obey $\sum_ib_{i\alpha}=\vartheta_\alpha$, so that, at fixed $\vartheta_\alpha$, they are parametrized by the two internal gauge fields. For a given mean-field ansatz, the Matsubara action of the parton theory is
\begin{equation}
    \label{eq:LagrangianAfterPartonDecomp}
    \begin{aligned}
        S^\text{Ma}[\lbrace \combG,\bar\psi_i,\psi_i\rbrace]
        &=\int_0^\beta \dd\tau\,
        L^\text{Ma},\\
        \text{with }L^\text{Ma}
        &=\sum_{i=1}^3\Big[\sum_{\mathbf r}
        \bar\psi_{i,\mathbf r}
        D_\tau[b_{i0}]\psi_{i,\mathbf r}
        +H_i[\combG]\Big],
    \end{aligned}
\end{equation}
with $D_\tau[b_{i0}]=\partial_\tau-b_{i0}$ and the Grassmann variables $\bar\psi_i,\psi_i$ of $f_i^\dagger,f_i$. Without species-mixing terms, the partons interact only through the internal gauge fields, and at fixed $\combG$, each species lives in a non-interacting lattice model,
\begin{equation}
    \label{eq:parton_hamiltonian}
    \begin{aligned}
        H_i[\combG](\tau)
        =&\sum_{\mathbf r}\sum_{a=1}^6
        \left[
        t^i_{\mathbf r a}
        e^{\ii b_{ia}(\tau,\mathbf r)}
        f^\dagger_{i\mathbf r}
        f_{i,\mathbf r+\boldsymbol\Delta_a}
        +\mathrm{H.c.}
        \right]\\
        &+\sum_{\mathbf r}
        w_i(\mathbf r)n_{i\mathbf r}.
    \end{aligned}
\end{equation}
The complex hopping amplitudes $t^i_{\mathbf r a}$ set the flux and band topology of the ansatz and are treated as parameters. The optional static onsite potentials $w_i(\mathbf r)$ break translations explicitly, which we need to reach the transition into the SX (Sec.~\ref{sec:PhysPicture}).

\begin{figure}[t]
    \centering
    \includegraphics[width=\columnwidth]{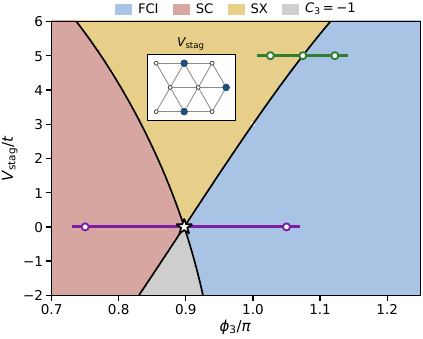}
    \caption{{\bf Phase diagram of the parton mean-field state}. Fractional Chern insulator (FCI), superconductor (SC) and semion crystal (SX) as a function of the hopping angle $\phi_3$ and the staggered potential $V_{\mathrm{stag}}$ on $f_3$ (inset: $\sqrt3\times\sqrt3$ pattern of SX). 
    At $V_{\mathrm{stag}}=0$, the three Dirac cones of $f_3$ close together and the FCI turns directly into the SC; a finite $V_{\mathrm{stag}}$ splits the cones and opens the SX phase, bounded by lines on which a single cone closes. Horizontal lines: tuning paths; circles: parameters of the spectral functions in Figs.~\ref{fig:FCI-SX_spectra} and~\ref{fig:FCI-SC_spectra}.}
    \label{fig:phase_diagram}
\end{figure}

Each parton has density $1/3$ per site and moves in its own background flux, $\Phi_1=-\pi/6$ and $\Phi_2=\Phi_3=\pi/3$ per triangle, with NN and NNN hoppings dressed by the Peierls phases of these fluxes. We parametrize the hopping amplitudes of species $i$ by an overall scale $t_i$ and an angle $\phi_i$,
\begin{equation}
    \label{eq:res:hoppingParametrization}
    \left(t^i_{\mathrm{NN}},t^i_{\mathrm{NNN}}\right) =t_i\left(\cos\phi_i,\sin\phi_i\right),
\end{equation}
where the angle sets the ratio of the two hoppings and thereby the band topology. We fix the gapped spectator partons at $\phi_1=1.7\pi$ and $\phi_2=1.1\pi$, which gives $C_1=-2$ and $C_2=1$, and drive all transitions through $f_3$. We tune three parameters: the angle $\phi_3$, which changes $C_3$; a staggered potential $w_3(\mathbf r)=V_{\mathrm{stag}}\cdot(\tfrac13,-\tfrac23,\tfrac13)$ on the three sublattices of a $\sqrt3\times\sqrt3$ pattern, which allows the single-cone transition into the SX; and the common relative amplitude $t_1=t_2=\lambda t$, with $t\equiv t_3$ our unit of energy, which we choose such that the mean-field state is stable (Sec.~\ref{sec:PartonIL}). We tune into the SC at $V_{\mathrm{stag}}=0$ and into the SX at $V_{\mathrm{stag}}=5t$ (Fig.~\ref{fig:phase_diagram}).

\subsection{Parton Polarization Kernels}
\label{sec:PartonKernels}

Before looking at the electromagnetic response of the whole parton system, Eq.~\eqref{eq:LagrangianAfterPartonDecomp}, we compute how each species responds to its combined field $\combG$. At fixed $\combG$, each species is a free lattice model, so this response can be computed exactly at all frequencies and momenta, and the Ioffe--Larkin rule of Sec.~\ref{sec:PartonIL} then only recombines it. Integrating out species $i$ defines its effective action through $\int\mathcal D[\bar\psi_i,\psi_i]\,e^{-S^\text{Ma}_i}\equiv e^{-S^\text{Ma}_{\mathrm{eff},i}[\combG]}$, and its quadratic coefficients,
\begin{equation}
    \label{eq:S_effQuadCoeff}
    \mathcal K_i^{\alpha\beta}(k)=
    \left.
    \frac{\delta^2 S^\text{Ma}_{\mathrm{eff},i}[\combG]}
    {\delta b_{i\alpha}(-k)\,\delta b_{i\beta}(k)}
    \right|_{\combG=0},
\end{equation}
are the polarization kernels of species $i$, in analogy to Eq.~\eqref{eq:MatsFormPolDef}.
We now further analyze the parton kernels Eq.~\eqref{eq:S_effQuadCoeff}. 
The first derivative of $S^\text{Ma}_{\mathrm{eff},i}$ introduced in Eq.~\eqref{eq:IntOutPartons} with respect to $\combG$ is the negative expectation value of the conserved current of species $i$,
\begin{equation}
    \label{eq:J_iFullConsCurrent}
    \mathcal J^\alpha_i[\combG](\tau,\mathbf r)=-\frac{\delta S^\text{Ma}[\lbrace b^j,\bar\psi_j,\psi_j\rbrace]}
    {\delta b_{i\alpha}(\tau,\mathbf r)},
\end{equation}
which, with $D_\tau[b_{i0}]=\partial_\tau-b_{i0}$, is the physical source current evaluated at imaginary time. Equation~\eqref{eq:S_effQuadCoeff} therefore becomes
\begin{equation}
    \label{eq:KinTermsOfJ}
    \mathcal K_i^{\alpha\beta}(k)
    =
    -\left.
    \frac{\delta}{\delta b_{i\beta}(k)}
    \left\langle \mathcal J^\alpha_i[\combG](k)\right\rangle
    \right|_{\combG=0}.
\end{equation}
The zeroth- and first-order terms of the current in $\combG$ are determined by the paramagnetic current operator $\mathcal J^\alpha_{i,p}$ and the diamagnetic contact operator $T_i^{\alpha\beta}$,
\begin{equation}
    \label{eq:current_and_stress_vertices}
    \begin{aligned}
        \mathcal J^\alpha_{i,p}(\tau,\mathbf r)
        &=-\left.
        \frac{\delta S^\text{Ma}}
        {\delta b_{i\alpha}(\tau,\mathbf r)}
        \right|_{\combG=0},\\
        T_i^{\alpha\beta}(\tau,\mathbf r;\tau',\mathbf r')
        &=\left.
        \frac{\delta^2 S^\text{Ma}}
        {\delta b_{i\alpha}(\tau,\mathbf r)\,
         \delta b_{i\beta}(\tau',\mathbf r')}
        \right|_{\combG=0},
    \end{aligned}
\end{equation}
such that
\begin{equation}
    \begin{aligned}
        &\mathcal J^\alpha_i[\combG](\tau,\mathbf r)
        ={}\mathcal J^\alpha_{i,p}(\tau,\mathbf r)\\
        &-\sum_{\mathbf r'}\int_0^\beta\dd\tau'\,
        T_i^{\alpha\beta}(\tau,\mathbf r;\tau',\mathbf r')
        b_{i\beta}(\tau',\mathbf r')
        +\mathcal O((\combG)^2).
    \end{aligned}
\end{equation}
For the parton theories Eq.~\eqref{eq:parton_hamiltonian}, we obtain
\begin{equation}
    \label{eq:paraOpDef}
    \begin{aligned}
        \mathcal J^0_{i,p}(\tau,\mathbf r)
        &=f^\dagger_{i,\mathbf r}f_{i,\mathbf r}
        =n_{i,\mathbf r},\\
        \mathcal J^a_{i,p}(\tau,\mathbf r)
        &=-\ii t^i_{\mathbf r a}
        f^\dagger_{i,\mathbf r}
        f_{i,\mathbf r+\boldsymbol\Delta_a}
        +\mathrm{H.c.},
    \end{aligned}
\end{equation}
and
\begin{equation}
    \label{eq:diaOpDef}
    \begin{aligned}
        T_i^{00}=T_i^{a0}=T_i^{0b}&=0,\\
        T_i^{ab}(\tau,\mathbf r;\tau',\mathbf r')
        &=-\delta_{ab}\,
        \delta(\tau-\tau')\,
        \delta_{\mathbf r\mathbf r'}\\
        &\quad\times
        \left[
        t^i_{\mathbf r a}
        f^\dagger_{i,\mathbf r}
        f_{i,\mathbf r+\boldsymbol\Delta_a}
        +\mathrm{H.c.}
        \right],
    \end{aligned}
\end{equation}
where the factor $\delta_{ab}$ follows from differentiating with respect to independent bond sources. The parton kernel then takes the form
\begin{equation}
    \label{eq:para_plus_dia}
    \begin{aligned}
        \mathcal K_i^{\alpha\beta}(k)
        &=-\frac{1}{N_{\mathbf r}}
        \sum_{\mathbf r,\mathbf r'}
        \int_0^\beta\dd\tau\,
        e^{\ii\nu_n\tau-\ii\mathbf k\cdot(\mathbf r-\mathbf r')}\\
        &
        \left\langle
        T_\tau \mathcal J^\alpha_{i,p}(\tau,\mathbf r)
        \mathcal J^\beta_{i,p}(0,\mathbf r')
        \right\rangle_{c}
        +\left\langle T_i^{\alpha\beta}(\ii\nu_n,\mathbf{k})\right\rangle \\
        \equiv{}&
        \Pi^{\alpha\beta}_{i,\mathrm{para}}(k)
        +D^{\alpha\beta}_{i,\mathrm{dia}},
    \end{aligned}
\end{equation}
where the expectation values are taken in the quadratic parton theory at vanishing source, and the subscript $c$ denotes the connected part. The paramagnetic bubble $\Pi_{i,\mathrm{para}}$ depends on momentum and frequency. The diamagnetic term $D_{i,\mathrm{dia}}$ is purely spatial and, by locality, independent of momentum and frequency. Both are evaluated exactly, since the parton Hamiltonians are quadratic.
Concretely, for the paramagnetic term we have
\begin{equation}
    \label{eq:Pi_para}
    \begin{aligned}
        \Pi^{\alpha\beta}_{i,\mathrm{para}}(\ii\nu_n,\mathbf k)
        ={}&\frac{1}{N_{\mathbf k}}
        \sum_{\bar{\mathbf k}',n,m}
        \frac{
        n_F(\xi^i_{n,\bar{\mathbf k}'})
        -
        n_F(\xi^i_{m,\bar{\mathbf k}'+\bar{\mathbf k}})
        }{
        \ii\nu_n
        -\left(
        \xi^i_{m,\bar{\mathbf k}'+\bar{\mathbf k}}
        -\xi^i_{n,\bar{\mathbf k}'}
        \right)}\\
        &\times
        \Gamma^{L,\alpha}_{i;nm}
        (\mathbf k,\bar{\mathbf k}'+\bar{\mathbf k})
        \Gamma^{R,\beta}_{i;mn}
        (\mathbf k,\bar{\mathbf k}'+\bar{\mathbf k}),
    \end{aligned}
\end{equation}
with the band energies $\xi^i_{n,\bar{\mathbf k}}$ of parton Hamiltonian Eq.~\eqref{eq:parton_hamiltonian} measured from the chemical potential, the Fermi function $n_F$, and the number $N_{\mathbf k}=N_{\mathbf r}$ of primitive momenta.
A momentum with a bar $\bar{\mathbf k}$ is the momentum $\mathbf k$ projected to the magnetic Brillouin zone, and $L$ and $R$ distinguish the two vertices of the bubble. The vertices $\Gamma^{L/R,\beta}_{i;mn} (\mathbf k,\bar{\mathbf k}'+\bar{\mathbf k})$, which contain the Bloch eigenvectors and the bond geometry, and the diamagnetic term are given in Appendix~\ref{app:vertices}.

\subsection{Lattice Ioffe--Larkin Rule}
\label{sec:PartonIL}

Since the action is quadratic in the parton fields $\bar\psi_i,\psi_i$, the partons can be integrated out exactly,
\begin{equation}
    \label{eq:IntOutPartons}
    \begin{aligned}
        \mathcal Z[A]
        &=\int\mathcal D[\lbrace a^\ell\rbrace]
        \prod_{i=1}^3\mathcal D[\bar\psi_i,\psi_i]\,
        e^{-S^\text{Ma}[\lbrace \combG[A,a_1,a_2],\bar\psi_i,\psi_i\rbrace]}\\
        &=\int\mathcal D[\lbrace a^\ell\rbrace]\,
        e^{-S^\text{Ma}_{\mathrm{eff}}[\lbrace \combG[A,a_1,a_2]\rbrace]},
    \end{aligned}
\end{equation}
with $S^\text{Ma}_{\mathrm{eff}}[\lbrace \combG\rbrace]=\sum_i S^\text{Ma}_{\mathrm{eff},i}[\combG]$ of Sec.~\ref{sec:PartonKernels}. The integration over the internal gauge fields cannot be done exactly, and we expand $S^\text{Ma}_{\mathrm{eff}}$ to second order in the combined fields $\combG$ whose quadratic coefficients are the parton kernels of Eq.~\eqref{eq:S_effQuadCoeff}, 
\begin{equation}
    \label{eq:S_effExpanded}
    \begin{aligned}
        S^\text{Ma}_{\mathrm{eff}}[\lbrace \combG\rbrace]
        =&\,S^\text{Ma}_{\mathrm{eff}}[0]
        +S^{M,(1)}_{\mathrm{eff}}[\lbrace \combG\rbrace]\\
        &+\frac12\sum_{i=1}^3\sum_k
        b_{i\alpha}(-k)\,
        \mathcal K_i^{\alpha\beta}(k)\,
        b_{i\beta}(k)
        +\mathcal O(b^3).
    \end{aligned}
\end{equation}
The terms linear in the internal gauge fields vanish when the mean-field state is stationary. The Gaussian integral over the internal gauge fields is then well defined only if the quadratic action is positive for all static flux configurations. Otherwise, the mean-field state is unstable towards a static pattern of internal fluxes and the formation of loop currents (Appendix~\ref{app:stability}). For such a stationary and stable state, we integrate out the internal gauge fields at Gaussian order. 

Before the integration, we fix their gauge. The internal fields are lattice gauge fields defined in bond space, whereas the external field enters through $\vartheta=EA$. A common gauge condition for all combined fields $\combG$ requires that $a_1$, $a_2$ and $EA$ have the same gauge redundancy, i.e., the same Ward vectors. For $a_1$ and $a_2$, this holds by construction. For $EA$, it follows from Eq.~\eqref{eq:ExplicitSourceEmbedding}: $E$ maps the Cartesian Ward vector $(\ii\nu_n,\mathbf k)$ exactly onto the lattice Ward vector of the bond fields, so that the Cartesian continuity equation and its lattice counterpart are equivalent (Appendix~\ref{app:Ward}). 
We now explicitly use the lattice Coulomb gauge for $\mathbf k\neq0$ and the temporal gauge for $\mathbf k=0$, $\nu_n\neq0$. For the external field, these correspond to well-defined Cartesian conditions, $\mathbf k^TE_{\mathrm{sp}}^\dagger E_{\mathrm{sp}}\mathbf A=0$ with the spatial block $E_{\mathrm{sp}}$ of $E$, and $A_0=0$, respectively. In a common basis of the resulting six-dimensional gauge-fixed space, we denote the reduced fields by $b_{i,\mathrm{fix}}$, $a_{\ell,\mathrm{fix}}$ and $\vartheta_{\mathrm{fix}}$, and the reduced parton kernels by $\mathcal K_{i,\mathrm{fix}}$. With the linear terms omitted, the normalized partition function of the quadratic fluctuation theory becomes
\begin{equation}
    \label{eq:IntOutInternalGaugeFields}
    \begin{aligned}
        \mathcal Z^{(2)}[A]
        &=\!\int\!\mathcal D[a_{\mathrm{fix}}]\exp\!\Big[{-\tfrac12}\textstyle\sum_{i,k}b_{i,\mathrm{fix}}(-k)^T\mathcal K_{i,\mathrm{fix}}b_{i,\mathrm{fix}}(k)\Big]\\
        &=\exp\bigg[
        -\frac12\sum_k
        \vartheta_{\mathrm{fix}}(-k)^T
        \mathcal K_{e,\mathrm{fix}}
        \vartheta_{\mathrm{fix}}(k)
        \bigg],
    \end{aligned}
\end{equation}
with all kernels evaluated at $k$. The electronic kernel obeys the Ioffe--Larkin composition rule~\cite{IoffeLarkin1989},
\begin{equation}
    \label{eq:LatticeIoffeLarkin}
    \mathcal K_{e,\mathrm{fix}}(k)=\left[\sum_{i=1}^3\mathcal K_{i,\mathrm{fix}}(k)^{-1}\right]^{-1},
\end{equation}
where the inverses are taken at each $(\ii\nu_n,\mathbf k)$ over the full six-dimensional gauge-fixed temporal-plus-bond space. The composition is therefore performed in bond space, before the electronic response is converted to Cartesian components, and the omitted longitudinal components of $\mathcal K_e$ are reconstructed from the Ward identities (Appendix~\ref{app:Ward}).

\begin{figure*}[t]
    \centering
    \includegraphics[width=0.8\textwidth]{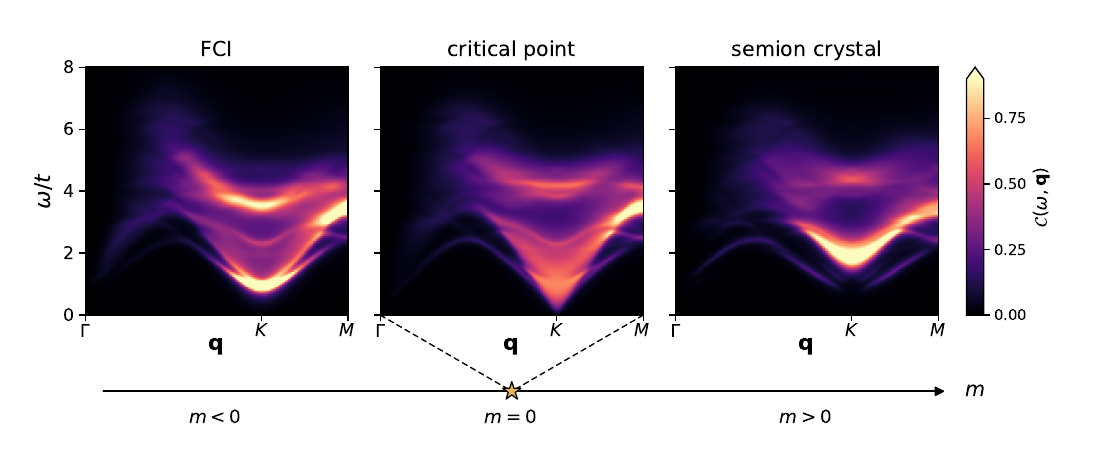}
    \caption{{\bf Density spectral function across the transition into the semion crystal}. $\mathcal C(\omega,\mathbf q)=-\operatorname{Im}K_R^{00}(\omega,\mathbf q)/\pi$ along $\Gamma$--$K$--$M$ of the primitive Brillouin zone, in the FCI (left), at the critical point (middle) and in the SX (right). In the FCI, the broad band of parton particle--hole excitations has a magnetoroton-like minimum at $K$, the ordering vector of the SX. At the critical point, this minimum turns into a gapless, V-shaped continuum, since the potential connects $\mathbf q$ and $\mathbf q+K$. In the SX, the gap reopens. The weak, sharp branches below the band are intra-cell gauge modes (Appendix~\ref{app:gaugemodes}). $V_{\mathrm{stag}}=5t$, $\lambda=1$, residual nearest-neighbor interaction $V=7.9\,t$, $L=360$, spectral broadening $\eta=0.1\,t$, $\beta t=1000$.}
    \label{fig:FCI-SX_spectra}
\end{figure*}

\subsection{Residual Density Interactions}
\label{sec:DensityRPA}

The parton Hamiltonians contain the interaction of Eq.~\eqref{eq:electron_hamiltonian} only through its mean-field decoupling, i.e., through the average densities. The fluctuations about this average,
\begin{equation}
    \label{eq:ResidualDensityInteraction}
    H_{\mathrm{res}}
    =
    \frac12\sum_{\mathbf k}
    V(\mathbf k)\,\delta n(\mathbf{-k})\delta n(\mathbf k),
    \qquad
    \delta n_{\mathbf r}=n_{\mathbf r}-\bar n_{\mathbf r},
\end{equation}
where $\bar n_{\mathbf r}$ is the reference density, are therefore not contained in the Ioffe--Larkin kernel. In FQH states, it is this interaction that shapes the collective modes of the density channel, including the magnetoroton~\cite{GMP1986}. We include it within the RPA, which sums repeated density interactions between Ioffe--Larkin kernels. 
Let $\mathcal K_e$ denote the Ioffe--Larkin kernel without $H_{\mathrm{res}}$, $P_0$ the projector onto the density channel, $(P_0)_{\alpha\beta}=\delta_{\alpha0}\delta_{\beta0}$, and $\Pi_e=\mathcal K_e^{00}$ the density block. Summing the repeated insertions at fixed $(\ii\nu_n,\mathbf k)$,
\begin{equation}
    \label{eq:FullTensorDensityRPADyson}
    \mathcal K_{e,\mathrm{RPA}}
    =\mathcal K_e+
    \mathcal K_e P_0 V P_0^\dagger
    \mathcal K_{e,\mathrm{RPA}},
\end{equation}
gives
\begin{equation}
    \label{eq:FullTensorDensityRPA}
    \mathcal K_{e,\mathrm{RPA}}
    =\mathcal K_e +\mathcal K_e P_0 V
    (\mathbb 1-\Pi_e V)^{-1}
    P_0^\dagger\mathcal K_e.
\end{equation}
Although the interaction acts only in the density channel, this expression corrects the full polarization tensor, including its mixed and spatial components, and since the correction contains $\mathcal K_e$ on both sides, it preserves the Ward identities. Here, $(\mathbb 1-\Pi_e V)^{-1}$ is the scalar $[1-V(\mathbf k)\mathcal K_e^{00}(\ii\nu_n,\mathbf k)]^{-1}$, and the RPA becomes unstable towards a static density wave at the momentum where $1-V(\mathbf k)\mathcal K_e^{00}(0,\mathbf k)$ first vanishes. 

The kernel $\mathcal K_{e,\mathrm{RPA}}$, converted to Cartesian components with Eq.~\eqref{eq:CartesianResponseFromBondResponse}, is the polarization tensor from which we obtain the observables of Sec.~\ref{sec:PolTensorBondSpace}. In the following two sections, we use it to study the collective response across the transition of the FCI  into the SX and the SC, respectively.

\section{Transition from Fractional Chern Insulator to Semion Crystal}
\label{sec:FCI-SX}

We first consider the transition from the FCI to the SX, where a single Dirac cone of $f_3$ closes. Such a transition was observed numerically in a spinful version of our model~\cite{Pichler2025microscopic}, where the SX can be interpreted as a chiral spin liquid on top of a charge density wave. Along the cut at $V_{\mathrm{stag}}=5t$ and $\lambda=1$ (Fig.~\ref{fig:phase_diagram}), $C_3$ changes from $1$ to $0$, so that $f_3$ loses its Hall response, and the remaining partons form the semion topological order of the SX on top of the $\sqrt3\times\sqrt3$ charge order. 
Due to the explicit translation breaking, the unit cell is tripled, resulting in a smaller Brillouin zone. In turn, primitive momenta that differ by $K$ are connected by the translation breaking potential, so that the kernels acquire an additional matrix structure (Appendix~\ref{app:vertices}). 

\textit{Spectral functions.---}The density response consists of a broad band of parton particle--hole excitations and of weak, sharp branches below it (Fig.~\ref{fig:FCI-SX_spectra}). 
In the FCI, the lower edge of the broad band has a pronounced minimum at $K$, where it also carries its largest weight~\cite{GMP1986,Kumar2022,emanuel2026,Goncalves2026charge}. This minimum lies well below the band gaps of the partons. It is therefore a collective mode, which is pulled down by the residual interaction. We regard it as the analog of the magnetoroton minimum, located at the ordering vector $K$ of the SX. At the critical point, this minimum extends down to $\omega\to0$, and the weight around $K$ forms a V-shaped continuum. Since the potential connects the primitive momenta $\mathbf q$ and $\mathbf q+K$, the electron density at $K$ couples to particle--hole pairs of the critical cone at small momenta, which are gapless at $m=0$. This gapless continuum at $K$ is therefore a generic feature of the transition, fixed by the critical cone and the translation breaking at the ordering vector. 
In the SX, the gap at $K$ reopens and the finite momentum spectrum looks similar to the FCI. 

\textit{Intra-cell gauge modes.---}The weak, sharp branches below the broad band form a single folded band, since $\Gamma$ and $K$ are equivalent in the reduced Brillouin zone (Fig.~\ref{fig:FCI-SX_spectra}). In contrast to the broad band, they hardly change across the transition, remain visible in the SX, and are insensitive to the critical cone of $f_3$ and to the residual interaction. They would be absent, if we chose a Cartesian composition, which uses the same parton kernels but restricts the internal gauge fields to smooth configurations (Appendix~\ref{app:gaugemodes}). They are connected with modes of the intra-cell configurations of the internal gauge fields. This can be understood as follows: an internal gauge field is a phase on every bond and thereby defines a flux through every triangle. A smooth field, as in the continuum theory, changes these fluxes only slowly from one unit cell to the next, so that all triangles within a unit cell see effectively the same change. The bond phases, however, can also redistribute the flux among the triangles of a unit cell without changing its average, e.g., by adding $+\varphi$ to the up and $-\varphi$ to the down triangles. Such loop fluxes have no counterpart in the continuum and are retained only in the bond-space composition. Since the internal gauge fields have no dynamics of their own, the energy of such a configuration is inherited from the partons: it is the cost with which the parton mean-field state responds to a redistribution of its fluxes $\Phi_i$. If this cost is smaller than the parton band gaps, the response to such a redistribution has sharp poles, which are the observed branches. Their gap therefore measures how stable the mean-field fluxes are toward the formation of loop fluxes, which correspond to loop currents on the physical level.

\begin{figure}[t]
    \centering
    \includegraphics[width=\columnwidth]{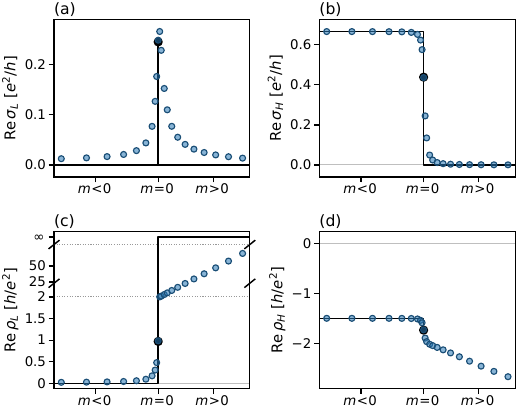}\\[1mm]
    \includegraphics[width=\columnwidth]{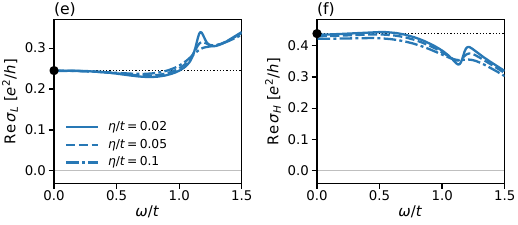}
    \caption{{\bf Electromagnetic response across the transition into the semion crystal}.
    (a--d) $\operatorname{Re}\sigma_L$, $\operatorname{Re}\sigma_H$, $\operatorname{Re}\rho_L$ and $\operatorname{Re}\rho_H$ at $\omega=0.005\,t$ and $\eta=0.02\,t$ (symbols). Black lines: clean dc limit ($\omega\to0$, $\eta\to0^+$) where it is universal, i.e., the quantized values of the FCI, $\sigma_L=\sigma_H=0$ and $\rho_L\to\infty$ in the SX, and the critical values of Eq.~\eqref{eq:res:criticalValuesSX} at $m=0$ (filled circles). The axis of (c) is linear below $2$, compressed above, and its top level stands for $\rho_L=\infty$. In the SX, $\rho_H$ is not universal.
    (e,f) Critical conductivities versus frequency for $\eta/t=0.02$ (solid), $0.05$ (dashed) and $0.1$ (dash-dotted), with the critical values (filled circles and dotted lines). Parameters are $V_{\mathrm{stag}}=5t$, $\lambda=1$, $L=1440$, $\beta t=1000$.}
    \label{fig:FCI-SX_transport}
\end{figure}

\begin{figure*}[t]
    \centering
    \includegraphics[width=0.8\textwidth]{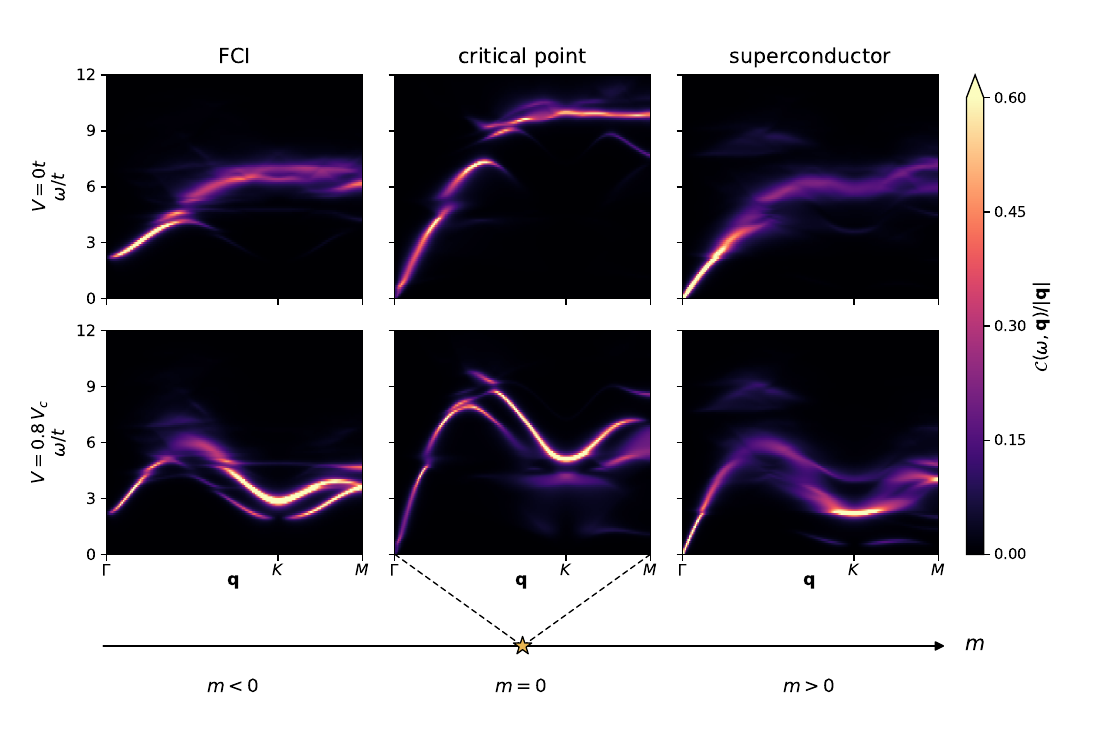}
    \caption{{\bf Momentum-rescaled density spectra across the transition from the fractional Chern insulator to the superconductor}. The color scale shows $\mathcal C(\omega,\mathbf q)/|\mathbf q|$ for nonzero momenta along $\Gamma$--$K$--$M$, with $V=0$ (top) and $V=0.8\,V_c$ (bottom). In the fractional Chern insulator, a sharp collective mode lies below the parton continua near $\Gamma$, and the interaction pulls spectral weight down to a magnetoroton-like minimum at $K$. At the critical point, a cone-shaped continuum emerges from $\Gamma$. The superconductor has a linearly dispersing Goldstone mode below the gapped parton continua. The additional weak branches below the continua are intra-cell gauge modes. From left to right, $\lambda=1.69$, $3.2$, and $1.74$, with $V/t=11.3$, $18.3$, and $11.5$ in the bottom row. $L=360$, $\eta=0.1\,t$, and $\beta t=1000$.}
    \label{fig:FCI-SC_spectra}
\end{figure*}

\textit{Universal response.---}At long wavelengths and low energies, the electromagnetic response of the FCI and of the SX is given by the Chern--Simons theories of Sec.~\ref{sec:PhysPicture}, and at the transition, by the critical theory of the Dirac cone of $f_3$. On the triangular lattice, the internal gauge fields have more degrees of freedom than the continuum Chern--Simons theory~\cite{Chen1993, Barkeshli2014, Lee2018, Yue_2026}: besides the smooth configurations, which produce the Chern--Simons terms, they also include the intra-cell configurations described above. As long as these are gapped, they can be integrated out at low energies. They then renormalize only nonuniversal coefficients, such as the polarizabilities, while the Chern--Simons terms, and with them the quantized and critical responses, remain unchanged. 

At the critical point, the response follows from the continuum theory of Refs.~\cite{Chen1993, Barkeshli2014, Lee2018, Yue_2026}, which we summarize in Appendix~\ref{app:continuum}. A massless Dirac cone has the frequency-independent conductivity $\sigma_L=\pi/8$, $\sigma_H=0$~\cite{Ludwig1994,Yue_2026}, the remaining states of $f_3$ contribute a Hall conductivity $C_{\mathrm{UV}}$, with $C_3=C_{\mathrm{UV}}-\tfrac{N_D}{2}\operatorname{sgn}(m)$, and the gapped spectators respond topologically. Adding the parton resistivities, with $-(C_1^{-1}+C_2^{-1})\,\epsilon=-\tfrac12\,\epsilon$ for the spectators, with $\epsilon=\left(\begin{smallmatrix}0&1\\-1&0\end{smallmatrix}\right)$, gives the critical resistivity tensor
\begin{equation}
    \label{eq:res:criticalRhoTensor}
    \rho_e^*=-\frac12\,\epsilon+\left[\frac{\pi N_D}{8}\,\mathbb 1+C_{\mathrm{UV}}\,\epsilon\right]^{-1}.
\end{equation}
For the transition into the SX, $N_D=1$ and $C_{\mathrm{UV}}=1/2$, so that
\begin{equation}
    \label{eq:res:criticalValuesSX}
    \begin{aligned}
        \sigma_L^*&=\frac{32\pi}{400+\pi^2}\approx0.245,
        &\sigma_H^*&=\frac{2(80+\pi^2)}{400+\pi^2}\approx0.439,\\
        \rho_L^*&=\frac{8\pi}{\pi^2+16}\approx0.971,
        &\rho_H^*&=-\frac{\pi^2+80}{2(\pi^2+16)}\approx-1.737.
    \end{aligned}
\end{equation}
These are the values of the Gaussian theory of the internal gauge fields, i.e., at the same level of approximation as our lattice calculation (Appendix~\ref{app:continuum}).

The continuum theory fixes the universal response in the clean dc limit, $\omega\to0$ and $\eta\to0^+$ [black lines and filled circles in Fig.~\ref{fig:FCI-SX_transport}(a--d)]. In the FCI, $\sigma_L=\rho_L=0$, $\sigma_H=2/3$ and $\rho_H=-3/2$. In the SX, both conductivities vanish, and since the resistivity of the trivially insulating $f_3$ dominates the sum of the parton resistivities $\rho_L$ diverges. At the critical point, all four components jump to the values of Eq.~\eqref{eq:res:criticalValuesSX}. Our lattice calculation reproduces this response (Fig.~\ref{fig:FCI-SX_transport}). Its deviations from the ideal values are due to the finite frequency and broadening of the probe, $z=\omega+\ii\eta$. A gapped insulator responds dielectrically, $\sigma_L\simeq-\ii\alpha z$ with a polarizability $\alpha$, so that the FCI has a small but finite $\operatorname{Re}\sigma_L=\alpha\eta$. In the SX, the gapped critical cone gives $f_3$ the conductivity $\sigma_{3,L}\simeq-\ii z/(6|m|)$ [Eq.~\eqref{eq:res:DiracSmallZ}], so that $\operatorname{Re}\rho_L\simeq6|m|\,\eta/(\omega^2+\eta^2)$ is large but finite and grows linearly with $|m|$. Close to the transition, the broadening smooths the jumps of the ideal curves, and $\operatorname{Re}\sigma_L$ is peaked, since the nearly gapless critical cone absorbs. At the critical point itself, the conductivities hardly depend on $\eta$ and stay close to the continuum values over a wide frequency range [Fig.~\ref{fig:FCI-SX_transport}(e,f)], whose width is set by the bands of our mean-field state, not by the critical theory.

In contrast to the FCI, the SX has no universal Hall resistivity. With $\sigma_3\simeq-\ii\alpha_3z\,\mathbb 1+c_3z^2\epsilon$ for the gapped $f_3$, the parton resistivities add up to $\rho_H\simeq-\tfrac12+c_3/\alpha_3^2$, which is finite but set by the nonuniversal coefficients $\alpha_3$ and $c_3$. Close to the transition, the critical cone dominates both, and Eq.~\eqref{eq:res:DiracSmallZ} gives $c_3/\alpha_3^2=-\tfrac32$, i.e., $\rho_H\simeq-2$, which the lattice calculation reproduces [Fig.~\ref{fig:FCI-SX_transport}(d)]. Deeper in the SX, $\rho_H$ keeps decreasing. With smooth internal gauge fields only, i.e., in the Cartesian composition (Appendix~\ref{app:gaugemodes}), it instead stays close to $-2$ (not shown). This drift therefore shows how the gapped intra-cell modes renormalize the nonuniversal coefficients.

Our results are obtained at temperatures well below all frequencies considered. The finite-frequency response can be probed by terahertz spectroscopy~\cite{Seo2024,xu_electronic_2024,Chen2024THz,chen_terahertz_2025,pierce_imaging_2025,xu_plasmon_2026}, and in the gapped phases, the quantized response also appears in dc transport.

\section{Transition from Fractional Chern Insulator to Superconductor}
\label{sec:FCI-SC}

Several recent numerical works have highlighted the possibility of direct, bandwidth-tuned transitions between FCIs and chiral topological superconductors~\cite{guerciFractionalizationChiralTopological2025, guerci2026topologicalSC, wangChiralSuperconductivityFractional2025, fonseca2026zoology, pichler2026attraction, ouyang2026chiral, LotricSimon2026direct, wang2026directtransitionfractionalchern}. We tune such a transition in our parton model at $V_{\mathrm{stag}}=0$, where the system is translation invariant, the three Dirac cones of $f_3$ close simultaneously at $\phi_c^{\mathrm{SC}}$, and $C_3$ changes from $1$ to $-2$. 

\textit{Spectral functions.---}Deep in the FCI, a sharp, gapped collective mode starts at $\Gamma$ and disperses upward, below the parton continua, which carry most of the weight at $V=0$ (Fig.~\ref{fig:FCI-SC_spectra}). The residual interaction transfers weight to lower energies, and at $V=0.8\,V_c$ the strongest band has its minimum at $K$. With further increasing $V$, this minimum would soften further and reach $\omega=0$ at $V=V_c$, where the RPA becomes unstable towards a $\sqrt3\times\sqrt3$ density wave. The magnetoroton-like minimum of the FCI is therefore located at the same wave vector as the pattern imposed explicitly on the cut towards the SX. It is a mode of the smooth fields and is also present in the Cartesian composition (Appendix~\ref{app:gaugemodes}). At the critical point, the weight at $\Gamma$ takes the form of a cone: it emerges linearly from $\omega=0$ and is concentrated at the edge $\omega\approx v|\mathbf q|$ of the particle--hole continuum within each of the three critical cones. Particle--hole pairs between different cones are gapless at $K$, but they hardly appear in the electronic response. The internal gauge fields bind the densities of all partons to the electron density, so that a density modulation of $f_3$ at $K$ requires the same modulation of the gapped spectators, which suppress it. In the SC, the spectrum is gapped except for a sharp mode whose energy vanishes linearly for $\mathbf q\to0$, the Goldstone mode already discussed in Sec.~\ref{sec:PhysPicture}. It involves only smooth phase fluctuations and is the same in the Cartesian composition. The residual interaction leaves it nearly unchanged, but shifts the band at $K$ down, as in the FCI.

\textit{Intra-cell gauge modes.---}As along the cut towards the SX discussed in  Sec.~\ref{sec:FCI-SX}, the intra-cell configurations of the internal gauge fields add weak branches below the continua. They are most visible in the FCI, where such a branch appears below the magnetoroton minimum and gains weight with increasing $V$, as it approaches the magnetoroton mode. 
The Goldstone mode of the SC is unaffected by the intra-cell configurations as it is a long-wavelength excitation (Appendix~\ref{app:gaugemodes}). Near this transition, the intra-cell modes at $\mathbf q=0$ are only weakly gapped, which shows up in the optical conductivity at the critical point, as we discuss below.

\begin{figure}[t]
    \centering
    \includegraphics[width=\columnwidth]{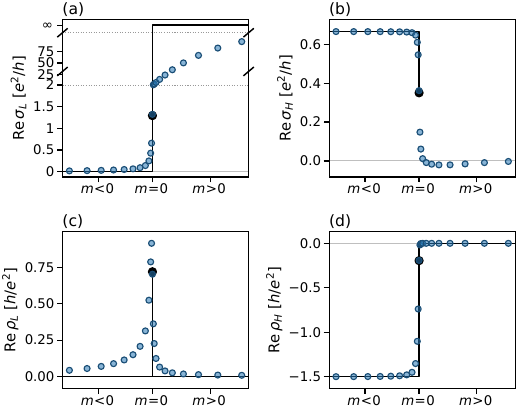}\\[1mm]
    \includegraphics[width=\columnwidth]{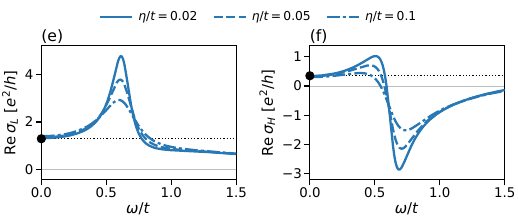}
    \caption{{\bf Electromagnetic response across the transition into the superconductor} along $\lambda_{\mathrm{SC}}(\phi_3)$ of Fig.~\ref{fig:stability}(a).
    (a--d) $\operatorname{Re}\sigma_L$, $\operatorname{Re}\sigma_H$, $\operatorname{Re}\rho_L$ and $\operatorname{Re}\rho_H$ at $\omega=0.005\,t$ and $\eta=0.02\,t$ (symbols). Black lines: clean dc limit ($\omega\to0$, $\eta\to0^+$) where it is universal, i.e., the quantized values of the FCI, $\sigma_L\to\infty$ and $\rho_L=\rho_H=0$ in the superconductor, and the critical values of Eq.~\eqref{eq:res:criticalValuesSC} at $m=0$ (filled circles). The axis of (a) is linear below $2$, compressed above, and its top level stands for $\sigma_L=\infty$; at finite $\eta$, $\operatorname{Re}\sigma_L$ is the broadened Drude peak. In the superconductor, $\sigma_H$ is not universal.
    (e,f) Critical conductivities versus frequency for $\eta/t=0.02$ (solid), $0.05$ (dashed) and $0.1$ (dash-dotted), with the critical values (filled circles and dotted lines). The absorption peak in $\operatorname{Re}\sigma_L$ together with the sign change of $\operatorname{Re}\sigma_H$ marks a chiral intra-cell gauge mode. The remaining parameters are $L=1440$, $\beta t=1000$.}
    \label{fig:FCI-SC_transport}
\end{figure}

\textit{Universal response.---}In the clean dc limit, the FCI again has $\sigma_L=\rho_L=0$, $\sigma_H=2/3$ and $\rho_H=-3/2$ [black lines in Fig.~\ref{fig:FCI-SC_transport}(a--d)]. In the SC, the topological terms cancel, $\sum_iC_i^{-1}=0$, and the polarizabilities of the partons give rise to a Drude response, $\sigma_L=\ii\rho_s/z$, whose weight is the superfluid stiffness $\rho_s$ discussed below. Hence, $\sigma_L$ diverges and $\rho_L=\rho_H=0$, while $\sigma_H$ is no longer fixed by the Chern numbers and takes small, nonquantized values that depend on the microscopic parameters of the partons. At the critical point, the continuum theory gives Eq.~\eqref{eq:res:criticalRhoTensor} with $N_D=3$ and $C_{\mathrm{UV}}=-1/2$,
\begin{equation}
    \label{eq:res:criticalValuesSC}
    \begin{aligned}
        \sigma_L^*&=\frac{32\pi}{3(16+\pi^2)}\approx1.295,
        &\sigma_H^*&=\frac{2(3\pi^2-16)}{3(16+\pi^2)}\approx0.351,\\
        \rho_L^*&=\frac{24\pi}{9\pi^2+16}\approx0.719,
        &\rho_H^*&=-\frac{9\pi^2-48}{2(9\pi^2+16)}\approx-0.195.
    \end{aligned}
\end{equation}
The lattice calculation reproduces this response [Fig.~\ref{fig:FCI-SC_transport}(a--d)]. As for the SX, its deviations from the ideal values are due to the finite frequency and broadening: in the FCI, $\operatorname{Re}\sigma_L$ is the small dielectric response, and in the SC, it is the broadened Drude peak $\rho_s\eta/(\omega^2+\eta^2)$, which is large but finite. The longitudinal resistivity is small in both phases, but for different reasons: in the FCI, $\sigma_L$ vanishes at finite $\sigma_H$, and in the SC, $\sigma_L$ diverges. Close to the transition, it is peaked, since at finite frequency $\sigma_L$ drops on the FCI side before $\sigma_H$ has reached its quantized value. At the critical point, all four components are close to Eq.~\eqref{eq:res:criticalValuesSC}. As for the SX, this agreement relies on gapped intra-cell modes. Here, however, they are only weakly gapped, which becomes visible at finite frequency.

\textit{Chiral resonance.---}At low frequencies, the critical conductivities stay close to Eq.~\eqref{eq:res:criticalValuesSC} [Fig.~\ref{fig:FCI-SC_transport}(e,f)]. At a frequency $\omega_0$ well below the spectator gaps, however, $\operatorname{Re}\sigma_L$ shows a pronounced absorption peak, and $\operatorname{Re}\sigma_H$ changes sign, from enhanced below $\omega_0$ to strongly negative above. This is the response of a single chiral mode at $\mathbf q=0$. Circularly polarized light couples to the current through $\sigma_\pm=\sigma_L\mp\ii\sigma_H$, and since time-reversal symmetry is broken, a mode can appear in only one of them, e.g., $\sigma_+\simeq\ii W/(\omega-\omega_0+\ii\gamma)$. Through $\sigma_L=(\sigma_++\sigma_-)/2$ and $\sigma_H=\ii(\sigma_+-\sigma_-)/2$, this single pole gives an absorption peak in $\operatorname{Re}\sigma_L$ and a dispersive term in $\operatorname{Re}\sigma_H$ that changes sign at $\omega_0$ (Appendix~\ref{app:gaugemodes}). The resonance is absent in the Cartesian composition, and $\omega_0$ coincides with the lowest intra-cell gauge mode at $\mathbf q=0$. It is an oscillation in which the flux through the next-nearest-neighbor loops of the unit cell is redistributed with angular momentum $\pm1$. Such a pattern transforms under rotations like a uniform current and therefore couples to a uniform field. This is the mode that becomes soft when the spectator partons become softer, i.e., when $\lambda$ is reduced (Appendix~\ref{app:gaugemodes}). The resonance is thus the finite-frequency precursor of this instability.

\begin{figure}[t]
    \centering
    \includegraphics[width=\columnwidth]{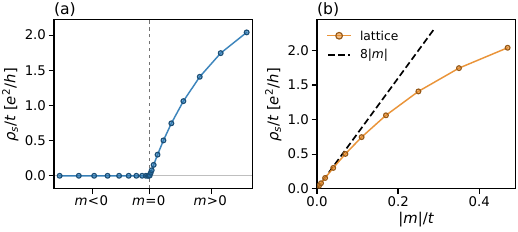}
    \caption{{\bf Superfluid stiffness across the transition into the superconductor} on the points of Fig.~\ref{fig:FCI-SC_transport}(a--d), in units of $t\,e^2/h$, from the static transverse response, Eq.~\eqref{eq:res:stiffness}, evaluated at the two smallest momenta of the mesh and extrapolated to $\mathbf q\to0$ ($L=1440$, $\beta t=1000$).
    (a) $\rho_s$ vanishes in the fractional Chern insulator and at the critical point and rises continuously in the superconductor.
    (b) $\rho_s$ as a function of the Dirac mass $|m|$ of the critical cones. The lattice stiffness (circles) approaches the parameter-free prediction $8|m|$ of Eq.~\eqref{eq:res:stiffnessDirac} (dashed). At larger $|m|$, the spectator partons, the bands of $f_3$ beyond the cones and the intra-cell gauge configurations reduce the stiffness.}
    \label{fig:FCI-SC_stiffness}
\end{figure}

\textit{Superfluid stiffness.---}The superfluid stiffness is the static transverse response at long wavelengths,
\begin{equation}
    \label{eq:res:stiffness}
    \rho_s=\lim_{\mathbf q\to0}K_R^T(\omega=0,\mathbf q),\qquad K_R^T\equiv\hat{\mathbf e}_T^\dagger K_R\,\hat{\mathbf e}_T,
\end{equation}
with the transverse unit vector $\hat{\mathbf e}_T\perp\mathbf q$. It plays the role of the order parameter of the SC: it vanishes in the FCI and at the critical point and rises continuously in the SC [Fig.~\ref{fig:FCI-SC_stiffness}(a)]. In the SC, it coincides with the weight of the Drude peak of the optical conductivity: for a superconductor without low-energy quasiparticles, the static limit, Eq.~\eqref{eq:res:stiffness}, and the uniform limit, $\mathbf q\to0$ before $\omega\to0$, agree. Its onset follows from the Ioffe--Larkin rule. At low frequencies, each gapped parton responds as $\sigma_i\simeq C_i\epsilon-\ii\alpha_iz$, with its polarizability $\alpha_i$ (Appendix~\ref{app:continuum}), and hence $\rho_i\simeq-C_i^{-1}\epsilon-\ii z\,\alpha_i/C_i^2$. In the SC, the Hall terms cancel in the sum of the parton resistivities, $\sum_iC_i^{-1}=0$, so that $\rho_e\simeq-\ii z\sum_i\alpha_i/C_i^2$, and the electrons have the Drude conductivity $\sigma_e\simeq\ii\rho_s/z$ with
\begin{equation}
    \label{eq:res:stiffnessDirac}
    \rho_s=\left[\sum_{i=1}^3\frac{\alpha_i}{C_i^2}\right]^{-1}\simeq\frac{6C_3^2}{N_D}\,|m|=8\,|m|.
\end{equation}
The most polarizable parton therefore limits the stiffness. Close to the transition, this is $f_3$, whose critical cones have the small gap $2|m|$ and hence the large polarizability $\alpha_3\simeq N_D/(6|m|)$, so that $\rho_s$ grows linearly with $|m|$. Since $m$ is known from the kernel of $f_3$, this is a test without free parameters, and the lattice stiffness indeed approaches $8|m|$ for $m\to0$ [Fig.~\ref{fig:FCI-SC_stiffness}(b)]. Further from the transition, the spectators, the bands of $f_3$ beyond the Dirac cones and the intra-cell gauge configurations add to $\sum_i\alpha_i/C_i^2$, and $\rho_s$ falls below the linear law. Its maximum deeper in the SC is a property of the tuning path, along which the spectators become softer (Appendix~\ref{app:stability}). Since $\rho_s$ can be measured directly through the kinetic inductance in microwave experiments~\cite{Tanaka2025}, its linear onset provides a further experimental fingerprint of the transition.

\section{Discussion and Outlook}
\label{sec:Outlook}

We have computed the full polarization tensor of a parton mean-field state on the lattice, with the internal gauge fields integrated out at Gaussian order on every bond, and applied it to the transitions of a $\nu=2/3$ FCI into an SC and an SX. The density spectral functions show a few characteristic features. The most prominent one is the minimum of the collective mode at the $K$ point, whose position and weight are controlled by the residual density interaction rather than by the parton bands alone: it moves down with increasing $V$, and its softening at $V=V_c$ marks the RPA instability towards the $\sqrt3\times\sqrt3$ density wave. In the SC, a sharp, linearly dispersing phase mode, the Goldstone mode, appears below the continua. Close to the critical points, the spectra are governed by the critical Dirac cones of the parton that drives the transition, with a cone-shaped particle--hole continuum at $\Gamma$ at the FCI--SC transition and at $K$ at the FCI--SX transition. Below the continua, weak branches appear, which are intra-cell modes of the internal gauge fields. 

Comparing the full calculation with the continuum Dirac theory and with the Cartesian composition of the same parton kernels separates these results into a universal part and a part that is specific to the lattice. Universality is restricted to long wavelengths and low energies, and in particular to the vicinity of the critical points, where the response is governed by the critical cones coupled to the internal gauge fields. As long as the intra-cell modes are gapped, the lattice calculation reproduces the critical conductivities at low frequencies and the linear onset $\rho_s\simeq8|m|$ of the stiffness. Fluctuations of the gauge fields beyond Gaussian order and interactions between the Dirac fermions modify the numerical values~\cite{Chen1993,Lee2018}, and the dc limit at finite temperature requires the scattering of thermally excited quasiparticles~\cite{Damle1997,Song2024}, which is absent at the mean-field level. 
Away from the critical points, the response is not universal. The energies and weights of the collective modes, the Hall resistivity of the SX and the resonance in the optical conductivity at the FCI--SC critical point depend on the full parton bands and on the intra-cell configurations of the internal gauge fields. They distinguish microscopic realizations that share the same critical theory.

The response computed here is accessible to existing probes. Terahertz spectroscopy measures the optical conductivity at $\mathbf q=0$~\cite{xu_electronic_2024,Chen2024THz,chen_terahertz_2025,pierce_imaging_2025,xu_plasmon_2026}, and the kinetic inductance in microwave measurements gives the superfluid stiffness~\cite{Tanaka2025}. Besides the critical conductivities and the onset of the stiffness, such measurements could detect the chiral resonance at the FCI--SC critical point, which appears in only one circular polarization: as a consequence there arises an absorption peak in $\operatorname{Re}\sigma_L$ together with a sign change of $\operatorname{Re}\sigma_H$. Since the resonance stems from the intra-cell gauge configurations that destabilize the mean-field state toward a state with loop-current order, its frequency indicates how close the system is to such an instability. At finite momentum, the quantum twisting microscope gives access to the density response~\cite{Inbar2023,Birkbeck2025,Peri2024,Pichler2024, xiao2024QTM, wei2025QTM}. Its momentum transfer is set by the twist angle between tip and sample, and its energy by the bias. Inelastic tunneling then measures the dynamic structure factor, which is proportional to the density spectral function computed here, and would resolve the minimum of the collective mode at $K$ and its softening, the critical continua and the phase mode of the SC.

For future work, it will be interesting to connect our parton theory more closely to a microscopic electronic Hamiltonian. The parton hopping amplitudes, the spectator amplitude $\lambda$ and the potential that drives the FCI--SX transition, which are tuning parameters in our present description, could be derived by decoupling the interaction of a continuum model of twisted MoTe$_2$ or rhombohedral graphene, projected to its Chern band, in the parton basis. Since the collective mode of the FCI softens at the ordering vector of the SX, such a treatment could generate the translation breaking of the SX spontaneously instead of imposing it. 

Another interesting direction for future work is to study the instabilities associated with the intra-cell modes. Along our tuning paths they are gapped, but for softer spectator partons they become soft, and the mean-field state becomes unstable towards a static pattern of loop fluxes of the internal gauge fields (Appendix~\ref{app:stability}). Since the internal fluxes are tied to the parton currents, and the partons carry the electron current, such a state has electronic loop currents within the unit cell, reminiscent of the staggered-flux states of parton theories of the cuprates~\cite{AffleckMarston1988,LeeNagaosaWen2006}. If the parton Chern numbers are unchanged, it combines the topological order of the FCI with loop-current order. It will be interesting to establish whether such phases occur in microscopic electronic models, and to identify their signatures. The loop currents break the rotation symmetry of the lattice and would appear as an anisotropy of the optical conductivity, while the approach to such a phase is signaled by the softening of the chiral resonance discussed above.

\textit{\textbf{Acknowledgments.}}--- We thank Clemens Kuhlenkamp, Johannes Hauschild, Sasank Budaraju, Eduard Koller, and Avedis Neehus for fruitful discussions. We acknowledge support from the Deutsche Forschungsgemeinschaft (DFG, German Research Foundation) under Germany’s Excellence Strategy--EXC--2111--390814868, TRR 360 – 492547816 and DFG grants No. KN1254/1-2, KN1254/2-1, the European Union (grant agreement No. 101169765), as well as the Munich Quantum Valley (MQV), which is supported by the Bavarian state government with funds from the Hightech Agenda Bayern Plus. This research was supported in part by grant NSF PHY-2309135 to the Kavli Institute for Theoretical Physics (KITP) during the KITP Program ``Engineering Fractionalization in Quantum Many-Body Systems: From New Quantum Materials to Quantum Simulators.''
\\
\textit{\textbf{Data availability.}}--- Data, data analysis, and simulation codes are available on Zenodo~\cite{zenodo}.
\\
\textit{\textbf{Use of AI tools.}}--- We have used Claude (Opus 5.5, Anthropic) and ChatGPT (Astra 6.0, OpenAI) to assist with code development, consistency checks, literature review, and language editing. The outputs are reviewed and revised by the authors.
\addtocontents{toc}{\string\tocdepth@munge}

\appendix

\section{Ward Identities and Gauge Fixing}
\label{app:Ward}

\textit{Ward identities.---}The parton current fulfills a continuity equation, which follows from the imaginary-time equation of motion of its density component,
\begin{equation}
    \partial_\tau \mathcal J_i^0[\combG](\tau,\mathbf r)
    =[H_i[\combG],\mathcal J_i^0[\combG](\tau,\mathbf r)].
\end{equation}
With our current convention, its Fourier transform reads
\begin{equation}
    \label{eq:Jbond_ContEq_omgk}
    (\ii\nu_n)\mathcal J_i^0[\combG](\ii\nu_n,\mathbf k)
    =
    \ii\sum_a
    \left[1-e^{-\ii\mathbf k\cdot\boldsymbol\Delta_a}\right]
    \mathcal J_i^a[\combG](\ii\nu_n,\mathbf k).
\end{equation}
With the lattice momentum and the left Ward vector,
\begin{equation}
    \label{eq:latMom_LWardVector}
    \begin{aligned}
        K_a^{\mathrm{lat}}(\mathbf k)
        &\equiv\ii\left[1-e^{-\ii\mathbf k\cdot\boldsymbol\Delta_a}\right],\\
        W_{L,\alpha}(\ii\nu_n,\mathbf k)
        &=\left(\ii\nu_n,\{-K_a^{\mathrm{lat}}(\mathbf k)\}\right)_\alpha,
    \end{aligned}
\end{equation}
the continuity equation becomes $W_{L,\alpha}(\ii\nu_n,\mathbf k)\mathcal J_i^\alpha[\combG](\ii\nu_n,\mathbf k)=0$. Differentiating the current expectation value with respect to the gauge field and using the continuity equation yields the left Ward identity. Using $\mathcal K_i^{\alpha\beta}(\ii\nu_n,\mathbf k)=\mathcal K_i^{\beta\alpha}(-\ii\nu_n,-\mathbf k)$ yields the right Ward identity, i.e.,
\begin{equation}
    \label{eq:bond_WardIdentities}
    \begin{aligned}
        W_{L,\alpha}(\ii\nu_n,\mathbf k)
        \mathcal K_i^{\alpha\beta}(\ii\nu_n,\mathbf k)&=0,\\
        \mathcal K_i^{\alpha\beta}(\ii\nu_n,\mathbf k)
        W_{R,\beta}(\ii\nu_n,\mathbf k)&=0,
    \end{aligned}
\end{equation}
with the right Ward vector
\begin{equation}
    \label{eq:right_WardVector}
    \begin{aligned}
        W_{R,\alpha}(\ii\nu_n,\mathbf k)
        &\equiv-W_{L,\alpha}(-\ii\nu_n,-\mathbf k)\\
        &=\left(\ii\nu_n,\{K_a^{\mathrm{lat}}(-\mathbf k)\}\right)_\alpha.
    \end{aligned}
\end{equation}
The Ward identities express the gauge redundancy of the quadratic action: gauge transformations shift the combined fields along $W_R$ at each Fourier mode, leaving the action unchanged. The same identities hold for the electronic kernel, by gauge invariance of the effective action after integrating out the internal gauge fields.

\textit{Gauge conditions.---}For nonzero lattice momentum, we impose the lattice Coulomb gauge,
\begin{equation}
    \label{eq:lattice_CoulombGauge}
    \sum_a K_a^{\mathrm{lat}}(\mathbf k)\,
    b_{ia}(\ii\nu_n,\mathbf k)=0,
\end{equation}
which removes the longitudinal spatial link component while retaining the temporal and the transverse spatial components. It is implemented by a $6\times5$ matrix $T(\mathbf k)$ whose columns form an orthonormal basis of the orthogonal complement of $\mathbf K^{\mathrm{lat}}(\mathbf k)$,
\begin{equation}
    \mathbf K^{\mathrm{lat}}(\mathbf k)^T T(\mathbf k)=0,
    \qquad
    T(\mathbf k)^\dagger T(\mathbf k)=I_5,
\end{equation}
which defines the gauge-fixing basis and the reduced kernel
\begin{equation}
    \label{eq:CoulombReducedKernel}
    P_C(\mathbf k)=
    \begin{pmatrix}
        1&0\\
        0&T(\mathbf k)
    \end{pmatrix},
    \qquad
    \mathcal K_i^C=P_C^\dagger\mathcal K_iP_C,
\end{equation}
i.e., one temporal and five spatial components, reducing the kernel from $7\times7$ to $6\times6$. At $\mathbf k=0$, the lattice momentum vanishes, $\mathbf K^{\mathrm{lat}}(\mathbf k=\mathbf{0})=\mathbf{0}$, and the Coulomb condition does not remove a gauge degree of freedom. We instead impose the temporal gauge, $b_{i0}=0$,
\begin{equation}
    \label{eq:TemporalReducedKernel}
    P_t=
    \begin{pmatrix}
        0_{1\times6}\\
        I_6
    \end{pmatrix},
    \qquad
    \mathcal K_i^t=P_t^\dagger\mathcal K_iP_t,
\end{equation}
retaining all six spatial components. After the composition Eq.~\eqref{eq:LatticeIoffeLarkin}, the omitted longitudinal components of $\mathcal K_e$ are reconstructed from the Ward identities.

\textit{Compatibility with the Cartesian probe.---}Fixing a common lattice gauge assumes that $a_1$, $a_2$ and $\vartheta[A]=EA$ share the same Ward vectors. For the lattice gauge fields $a_1$ and $a_2$, this holds by construction. For $\vartheta=EA$, which inherits its redundancy from the Cartesian field, it follows from the structure of the Cartesian embedding $E(\mathbf{k})$, see Eq.~\eqref{eq:ExplicitSourceEmbedding}. In Cartesian space, the continuity equation reads
\begin{equation}
    (\ii\nu_n)J_e^0(\ii\nu_n,\mathbf k)
    +\mathbf k\cdot\mathbf J_e(\ii\nu_n,\mathbf k)=0,
\end{equation}
i.e., $W_{L,\mu}^{\mathrm{cart}}J_e^\mu=0$ with the Cartesian Ward vector
\begin{equation}
    W_{L,\mu}^{\mathrm{cart}}(\ii\nu_n,\mathbf{k})=(\ii\nu_n,\mathbf{k})_\mu.
\end{equation}
With $J_e=E^\dagger\mathcal J_e$ and $W_{L}^{\mathrm{cart}}(\ii\nu_n,\mathbf{k})E(\mathbf{k})^\dagger=W_{L}(\ii\nu_n,\mathbf{k})$, which follows from $\mathbf{k}\cdot\mathbf{\Delta}_a(e^{-\ii\mathbf{k}\cdot\mathbf{\Delta}_a}-1)/(-\ii\mathbf{k}\cdot\mathbf{\Delta}_a)=-K_a^{\mathrm{lat}}(\mathbf k)$, the Cartesian continuity equation is equivalent to the lattice one, $W_{L,\alpha}\mathcal J^\alpha=0$, so that the Ward direction maps exactly between $A$ and $\vartheta[A]$. The lattice Coulomb condition for $\vartheta$,
\begin{equation}
    \label{eq:CompatibleCartesianCoulombGauge}
    \begin{aligned}
        0&=\mathbf K^{\mathrm{lat}}(\mathbf k)^T \vartheta_{\mathrm{sp}}[A]=
        \mathbf K^{\mathrm{lat}}(\mathbf k)^T E_{\mathrm{sp}}(\mathbf k)\mathbf A \\
        &=-\mathbf k^T E_{\mathrm{sp}}(\mathbf k)^\dagger
        E_{\mathrm{sp}}(\mathbf k)\mathbf A,
    \end{aligned}
\end{equation}
translates into the Cartesian condition $\mathbf k^T E_{\mathrm{sp}}^\dagger E_{\mathrm{sp}}\mathbf A=0$, which is well defined because $E_{\mathrm{sp}}^\dagger E_{\mathrm{sp}}$ has full rank for $\mathbf{k}\neq 0$. The temporal gauge at $\mathbf k=0$, $\nu_n\neq0$, is directly inherited by the Cartesian field, $A_0=0$, since $E_{00}=1$ and $E_{a0}=E_{0j}=0$.

\textit{Explicit translation breaking.---}Since the onsite potentials commute with the local densities, the continuity equation is unchanged, and for every pair $G,G'$,
\begin{equation}
    \label{eq:MixedGWardIdentities}
    \begin{aligned}
        W_{L,\alpha}(\ii\nu_n,\mathbf k_G)\,
        \mathcal K_i^{G\alpha,G'\beta}
        (\ii\nu_n,\bar{\mathbf k})&=0,\\
        \mathcal K_i^{G\alpha,G'\beta}
        (\ii\nu_n,\bar{\mathbf k})\,
        W_{R,\beta}(\ii\nu_n,\mathbf k_{G'})&=0.
    \end{aligned}
\end{equation}
We therefore fix the gauge separately for each $\mathbf{G}$, using the block-diagonal basis
\begin{equation}
    \mathcal P_{\mathrm{fix}}=\bigoplus_G P_{\mathrm{fix}}(\ii\nu_n,\mathbf k_G),
\end{equation}
where each block implements the Coulomb or temporal gauge, and $\mathcal K_{i,\mathrm{fix}}=\mathcal P_{\mathrm{fix}}^\dagger\mathcal K_i\mathcal P_{\mathrm{fix}}$ enters Eq.~\eqref{eq:LatticeIoffeLarkin}. The full electronic kernel is again reconstructed from the Ward identities.

\section{Band Vertices of the Parton Kernels}
\label{app:vertices}

We choose a common magnetic unit cell for the parton species and write a primitive lattice position as $\mathbf r=\mathbf x+\mathbf d_s$, where $\mathbf x$ labels the magnetic unit cell and $\mathbf d_s$, $s=0,\ldots,r-1$, the positions within it. The hopping amplitudes depend on the starting site, $t^i_{\mathbf r a}\equiv t^i_{s,a}$, and a bond $\boldsymbol\Delta_a$ starting at $\mathbf r=\mathbf x+\mathbf d_s$ ends at $\mathbf r+\boldsymbol\Delta_a=\mathbf x_{s,a}+\mathbf d_{s_a}$, so that
\begin{equation}
    \boldsymbol\Delta_a
    =
    \mathbf x_{s,a}-\mathbf x+\mathbf d_{s_a}-\mathbf d_s
    \equiv\mathbf D_a^s+\boldsymbol d_a^s.
\end{equation}
Primitive momenta are decomposed as $\mathbf k=\mathbf G_{\mathbf k}+\bar{\mathbf k}$ with a magnetic reciprocal lattice vector $\mathbf G_{\mathbf k}$, and $N_{\bar{\mathbf k}}=N_{\mathbf k}/r$ is the number of magnetic unit cells. We use the cell-coordinate Bloch convention
\begin{equation}
    \label{eq:partonBlochConvention}
    f_{i,\mathbf x+\mathbf d_s}
    =\frac{1}{\sqrt{N_{\bar{\mathbf k}}}}
    \sum_{\bar{\mathbf k}}
    e^{\ii\bar{\mathbf k}\cdot\mathbf x}
    f_{i,s}(\bar{\mathbf k}),
    \quad
    f_{i,s}(\bar{\mathbf k})
    =\sum_n
    u^{i,\bar{\mathbf k}}_{s,n}
    \gamma^i_{n,\bar{\mathbf k}},
\end{equation}
where $u^{i,\bar{\mathbf k}}_{s,n}$ are the normalized eigenvectors of the parton Bloch Hamiltonian and $\gamma^i_{n,\bar{\mathbf k}}$ annihilates a parton in band $n$. Sums of magnetic momenta are understood modulo magnetic reciprocal lattice vectors. The left temporal and spatial vertices of Eq.~\eqref{eq:Pi_para} are
\begin{equation}
    \label{eq:0_vertex_left}
    \Gamma^{L,0}_{i;nm}
    (\mathbf k,\bar{\mathbf k}'+\bar{\mathbf k})
    =
    \sum_s
    e^{-\ii\mathbf k\cdot\mathbf d_s}
    \left(u^{i,\bar{\mathbf k}'}_{s,n}\right)^*
    u^{i,\bar{\mathbf k}'+\bar{\mathbf k}}_{s,m}
\end{equation}
and
\begin{equation}
    \label{eq:bond_vertex_left}
    \begin{aligned}
        \Gamma^{L,a}_{i;nm}
        &(\mathbf k,\bar{\mathbf k}'+\bar{\mathbf k})
        =
        -\ii\sum_s e^{-\ii\mathbf k\cdot\mathbf d_s}
        \bigg[
        t^i_{s,a}
        e^{+\ii(\bar{\mathbf k}'+\bar{\mathbf k})\cdot\mathbf D_a^s}\\
        &\qquad\times
        \left(u^{i,\bar{\mathbf k}'}_{s,n}\right)^*
        u^{i,\bar{\mathbf k}'+\bar{\mathbf k}}_{s_a,m}\\
        &\qquad-
        \left(t^i_{s,a}\right)^*
        e^{-\ii\bar{\mathbf k}'\cdot\mathbf D_a^s}
        \left(u^{i,\bar{\mathbf k}'}_{s_a,n}\right)^*
        u^{i,\bar{\mathbf k}'+\bar{\mathbf k}}_{s,m}
        \bigg],
    \end{aligned}
\end{equation}
and the right vertices follow from
\begin{equation}
    \label{eq:method_bond_vertex_right}
    \Gamma^{R,\alpha}_{i;mn}
    (\mathbf k,\bar{\mathbf k}'+\bar{\mathbf k})
    =
    \left[
    \Gamma^{L,\alpha}_{i;nm}
    (\mathbf k,\bar{\mathbf k}'+\bar{\mathbf k})
    \right]^*.
\end{equation}
The diamagnetic contribution of the bonds starting on sublattice $s$, normalized per primitive site, is
\begin{equation}
    \label{eq:diamagnetic_term}
    \begin{aligned}
        \mathcal D^i_{sa}
        =-\frac{1}{N_{\mathbf k}}
        \sum_{\bar{\mathbf k},n}
        \bigg[
        &t^i_{s,a}
        e^{\ii\bar{\mathbf k}\cdot\mathbf D_a^s}
        \left(u^{i,\bar{\mathbf k}}_{s,n}\right)^*
        u^{i,\bar{\mathbf k}}_{s_a,n}
        n_F(\xi^i_{n,\bar{\mathbf k}})\\
        &+\mathrm{c.c.}
        \bigg],
    \end{aligned}
\end{equation}
and the contact contribution to the kernel is
\begin{equation}
    D^{ab}_{i,\mathrm{dia}}
    =
    \delta_{ab}\sum_s\mathcal D^i_{sa},
    \qquad
    D^{00}_{i,\mathrm{dia}}
    =
    D^{0a}_{i,\mathrm{dia}}
    =
    D^{a0}_{i,\mathrm{dia}}
    =0.
\end{equation}

\textit{Explicit translation breaking.---}With onsite potentials $w_i(\mathbf r)$ that are periodic in an enlarged unit cell, as on the cut towards the SX, the response remains diagonal in frequency and in the momentum $\bar{\mathbf k}$ of the reduced Brillouin zone, but mixes the primitive momenta $\mathbf k_G=\bar{\mathbf k}+\mathbf G$ that are folded onto it, where $\mathbf G$ runs over the reciprocal lattice vectors of the enlarged cell. The parton kernels then become matrices $\mathcal K_i^{G\alpha,G'\beta}(\ii\nu_n,\bar{\mathbf k})$, which follow from the same band sum, Eq.~\eqref{eq:Pi_para}, with the left and right vertices evaluated at $\mathbf k_G$ and $\mathbf k_{G'}$. Since the potentials commute with the local densities, the Ward identities and the gauge fixing hold blockwise for each $\mathbf k_G$ (Appendix~\ref{app:Ward}), and the Ioffe--Larkin rule, Eq.~\eqref{eq:LatticeIoffeLarkin}, applies with the inverses taken in the enlarged space. The internal gauge fields at different $\mathbf k_G$ are thus integrated out together, which couples the response at primitive momenta that differ by a reciprocal vector of the enlarged cell. The RPA, Eq.~\eqref{eq:FullTensorDensityRPA}, acts in the same enlarged space, and the density response at a primitive momentum $\mathbf k_G$ is the diagonal element $\mathcal K_e^{G0,G0}(\ii\nu_n,\bar{\mathbf k})$.

\section{Gaussian Action, Stationarity and Stability}
\label{app:stability}
\begin{figure}[t]
    \centering
    \includegraphics[width=\columnwidth]{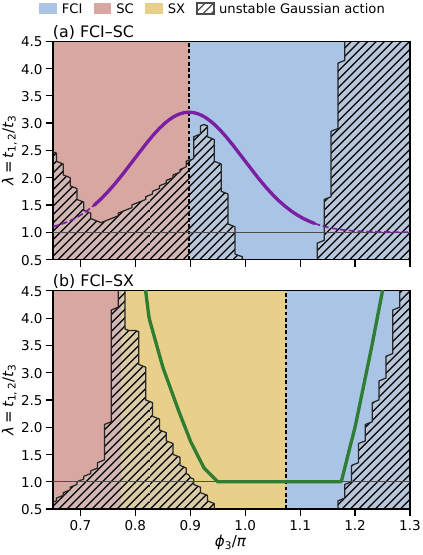}
    \caption{{\bf Stability of the parton mean-field state} on the cuts towards the superconductor [(a), $V_{\mathrm{stag}}=0$] and the semion crystal [(b), $V_{\mathrm{stag}}=5t$], versus $\phi_3$ and the spectator amplitude $\lambda=t_1/t_3=t_2/t_3$. Hatched: the static Gaussian action of the internal gauge fields is not positive, i.e., a static redistribution of the internal fluxes lowers it, and the mean-field state is unstable. Near the transition into the superconductor this happens at $\lambda=1$, and stiffer spectators remove the instability; near the transition into the semion crystal, $\lambda=1$ is stable. Thick lines: tuning paths, in (a) $\lambda_{\mathrm{SC}}(\phi_3)=1+2.2\,e^{-(\phi_3-\phi_c)^2/2w^2}$ with $w=0.1\pi$, in (b) $\lambda=1$ for $0.95\pi\leq\phi_3\leq1.175\pi$; thin dashed continuations: outside the range used; vertical dashed lines: critical points.}
    \label{fig:stability}
\end{figure}

In this appendix, we write the Gaussian action of the internal gauge fields explicitly, derive the two conditions necessary for the Gaussian treatment of Sec.~\ref{sec:PartonIL}, and check them along the tuning paths.

\textit{Explicit form of the Gaussian action.---}Before integrating out the internal gauge fields, we write the quadratic action Eq.~\eqref{eq:S_effExpanded} explicitly in terms of $a_1$, $a_2$ and $\vartheta$. This form has two purposes. It shows under which conditions a Gaussian treatment of the internal gauge fields is justified, and it identifies their Gaussian kernel, which determines both the electronic response and the stability of the mean-field state. We use the charge assignment $(q_1,q_2,q_3)=(0,0,1)$ of Fig.~\ref{fig:overview}(a), for which $b_1=a_1$, $b_2=a_2-a_1$ and $b_3=\vartheta-a_2$. Other assignments differ by a shift of the internal gauge fields and give the same electronic response. With the equilibrium densities and bond currents of the partons, $\bar{\mathcal J}_i^\alpha(k)\equiv\langle\mathcal J_i^\alpha(k)\rangle$, with the currents $\mathcal J_i^\alpha$ of Eq.~\eqref{eq:J_iFullConsCurrent}, the effective action reads
\begin{equation}
    \label{eq:ActionChargeAssignment}
    \begin{aligned}
        S^\text{Ma}_{\mathrm{eff}}
        ={}&S^\text{Ma}_{\mathrm{eff}}[0]
        -\sum_k\Big[(\bar{\mathcal J}_1-\bar{\mathcal J}_2)(-k)\cdot a_1(k)\\
        &\qquad+(\bar{\mathcal J}_2-\bar{\mathcal J}_3)(-k)\cdot a_2(k)
        +\bar{\mathcal J}_3(-k)\cdot\vartheta(k)\Big]\\
        &+\frac12\sum_k
        \begin{pmatrix}a_1\\a_2\end{pmatrix}^{\!T}\!\!(-k)\,
        H(k)
        \begin{pmatrix}a_1\\a_2\end{pmatrix}\!(k)\\
        &-\sum_k a_2(-k)^T\mathcal K_3(k)\vartheta(k)\\
        &+\frac12\sum_k\vartheta(-k)^T\mathcal K_3(k)\vartheta(k)
        +\mathcal O(b^3),
    \end{aligned}
\end{equation}
where $H(k)$ is the Gaussian kernel of the internal gauge fields,
\begin{equation}
    \label{eq:GaugeHessian}
    H(k)=\begin{pmatrix}\mathcal K_1(k)+\mathcal K_2(k) & -\mathcal K_2(k)\\ -\mathcal K_2(k) & \mathcal K_2(k)+\mathcal K_3(k)\end{pmatrix}.
\end{equation}
The kernel $H$ determines both the electronic response and the stability of the mean-field state. Its inverse is the propagator of the internal gauge fields at fixed probe, whose poles are the collective modes of the gauge fields. The terms of $S^\text{Ma}_{\mathrm{eff}}$ that are linear in the internal gauge fields vanish for a stationary state (Sec.~\ref{sec:PartonIL}).
In the cross term, we used $\mathcal K_i^{\alpha\beta}(k)=\mathcal K_i^{\beta\alpha}(-k)$, which follows from Eq.~\eqref{eq:S_effQuadCoeff}. The term linear in $\vartheta$ describes the equilibrium density and current of the electrons and is omitted when defining the quadratic response. The Gaussian treatment of $a_1$ and $a_2$ requires two conditions, stationarity and stability, which can be read off directly from Eq.~\eqref{eq:ActionChargeAssignment}.

\textit{Stationarity.---}The terms linear in $a_1$ and $a_2$ vanish if all partons have the same equilibrium densities, as required by the constraint Eq.~\eqref{eq:PartonPhysConstraint}, and the same bond currents, $\bar{\mathcal J}_1=\bar{\mathcal J}_2=\bar{\mathcal J}_3$. On the FCI--SC cut, this holds by symmetry: all densities are uniform, and all parton bond currents vanish by magnetic translation and magnetic $C_2$ symmetry. On the FCI--SX cut, the potential acts only on $f_3$, which makes its density nonuniform and induces weak loop currents, while the spectators remain uniform. We neglect these linear terms, i.e., we assume stationarity and regard the potential as a phenomenological way to drive $f_3$ through a single-cone transition. To test this assumption, we have also constructed a fully stationary SX. In this state, each parton carries its own $\sqrt3\times\sqrt3$ potential, chosen such that all partons have the same density modulation, together with static NNN-loop fluxes that make their bond currents equal, so that the terms linear in $a_1$ and $a_2$ vanish. Such a stationary SX exists only in a narrow window close to the point where the SX wedge closes at $V_{\mathrm{stag}}=0$ (Fig.~\ref{fig:phase_diagram}). There, its critical conductivities agree with those obtained with the potential on $f_3$ alone to within $4\%$, justifying our choice. 

\textit{Stability.---}The lattice Ioffe--Larkin framework provides not only the response of a parton mean-field state, but also a test of its stability against fluctuations of the internal gauge fields. In the static limit, $H(\mathbf q)\equiv H(\ii\nu_n=0,\mathbf q)$ of Eq.~\eqref{eq:GaugeHessian} is the second derivative of the free energy with respect to static internal gauge fields at momentum $\mathbf q$. In its current sector, it measures the energy cost of redistributing static link phases, and thereby flux, among the partons. The mean-field state is a stable saddle point only if this cost is positive for all such redistributions, i.e., if $H(\mathbf q)$ is positive in the current sector of the gauge-fixed basis at all momenta. Only then does the Gaussian integral over the internal gauge fields converge. The density sector, which contains the Lagrange multipliers of the equal-density constraint, is negative by construction, since the temporal components are integrated along the imaginary axis, and does not signal an instability. A negative eigenvalue in the current sector, in contrast, signals that the parton mean-field state is unstable towards a state with a static internal flux pattern at the corresponding momentum. Since the parton kernels are formulated in the full bond space, the stability test includes intra-cell configurations of the gauge fields that a continuum theory cannot resolve (Sec.~\ref{sec:FCI-SX}). These turn out to be decisive. For equal hopping amplitudes, $\lambda=1$, the current sector has negative eigenvalues in a wide region around the FCI--SC transition [Fig.~\ref{fig:stability}(a)]. The softest configurations redistribute the flux through the NNN triangles among the partons, so that the assumed mean-field state is not a stable saddle point there. Stiffer spectators remove this instability, and we work along tuning paths $\lambda(\phi_3)$ on which $H(\mathbf q)$ is positive at all momenta. However, the soft intra-cell configurations remain visible along the stable path as discussed in the main text. 
On the FCI--SX cut, the state with $\lambda=1$ is stable close to the transition [Fig.~\ref{fig:stability}(b)].

\section{Continuum Dirac Theory}
\label{app:continuum}

Here we summarize the continuum theory of the critical points~\cite{Chen1993,Ludwig1994,Lee2018,Song2024,Yue_2026}, to the extent that we use it in Secs.~\ref{sec:FCI-SX} and~\ref{sec:FCI-SC}. Close to both transitions, the low-energy excitations of $f_3$ are $N_D$ two-component Dirac fermions with velocity $v$ and mass $m$, with $N_D=3$ at the FCI--SC and $N_D=1$ at the FCI--SX transition, while $f_1$ and $f_2$ remain gapped.

\textit{Dirac partons.---}From the one-loop kernel of a single massive Dirac cone~\cite{Yue_2026}, the conductivity at $\mathbf q=0$ is
\begin{equation}
    \label{eq:res:DiracSigma}
    \begin{aligned}
        \sigma_L^{D}(z)&=\frac{\ii}{2}\left[\frac{|m|}{z}-\frac{z^2+4m^2}{4z^2}\ln\frac{2|m|+z}{2|m|-z}\right],\\
        \sigma_H^{D}(z)&=-\frac{m}{2z}\ln\frac{2|m|+z}{2|m|-z},
    \end{aligned}
\end{equation}
with the principal branch of the logarithm. At $m=0$, it takes the universal values $\sigma_L^D=\pi/8$ and $\sigma_H^D=0$ at all frequencies~\cite{Ludwig1994}, while for $|z|\ll|m|$, i.e., deeper in the phases, it reduces to a dielectric response and a half-quantized Hall conductivity,
\begin{equation}
    \label{eq:res:DiracSmallZ}
    \sigma_L^D\simeq-\frac{\ii z}{6|m|},
    \qquad
    \sigma_H^D\simeq-\frac{\operatorname{sgn}(m)}{2}-\frac{\operatorname{sgn}(m)\,z^2}{24m^2}.
\end{equation}
The parton $f_3$ consists of $N_D$ such cones and of its remaining, gapped states, which contribute a Hall conductivity $C_{\mathrm{UV}}$. Requiring that
\begin{equation}
    \label{eq:res:CUV}
    C_3=C_{\mathrm{UV}}-\frac{N_D}{2}\operatorname{sgn}(m)
\end{equation}
reproduces the lattice Chern numbers on both sides gives $C_{\mathrm{UV}}=-1/2$ for the FCI--SC ($N_D=3$) and $C_{\mathrm{UV}}=+1/2$ for the FCI--SX transition ($N_D=1$), in agreement with Fig.~\ref{fig:overview}(d). The spectators, with gaps $\Delta_i$, respond as
\begin{equation}
    \label{eq:res:spectatorSigma}
    \sigma_i=-\ii\alpha_iz\,\mathbb 1+\left(C_i+c_iz^2\right)\epsilon+\mathcal O(z^3)
\end{equation}
for $|z|\ll\Delta_i$, with nonuniversal $\alpha_i\sim1/\Delta_i$ and $c_i\sim1/\Delta_i^2$, and are purely topologically at leading order.

\begin{figure*}[t]
    \centering
    \includegraphics[width=\textwidth]{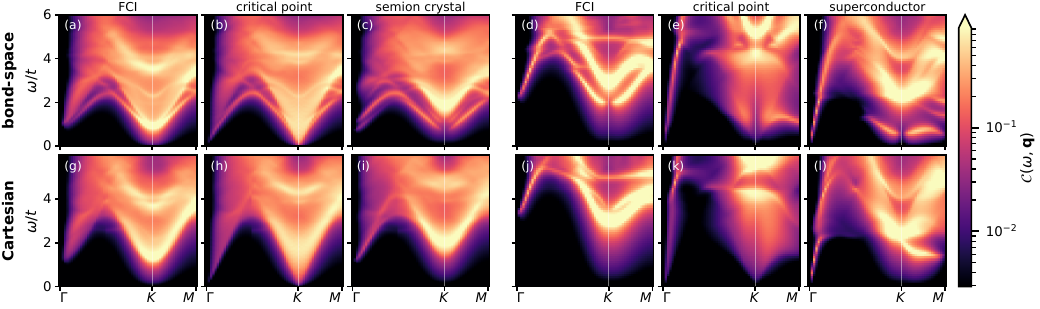}
    \caption{{\bf Intra-cell gauge modes}. $\mathcal C(\omega,\mathbf q)$ on a logarithmic scale in bond space (top) and in the Cartesian composition of the same parton kernels (bottom), at the points of Figs.~\ref{fig:FCI-SX_spectra} (a--c, g--i) and~\ref{fig:FCI-SC_spectra} (d--f, j--l). The broad bands, the minima at $K$ and the Goldstone mode appear in both rows, whereas the weak, sharp branches below the continua appear only in bond space. They are the intra-cell gauge modes. Parameters as in Figs.~\ref{fig:FCI-SX_spectra} and~\ref{fig:FCI-SC_spectra} with $L=120$.}
    \label{fig:gaugemodes}
\end{figure*}

\textit{Composition.---}In the continuum, the internal gauge fields are uniform at $\mathbf q=0$, and the Ioffe--Larkin rule reduces to the addition of the parton resistivities~\cite{IoffeLarkin1989,Yue_2026}, $\rho_e=\sum_i\rho_i$. At $m=0$, the spectators add $-(C_1^{-1}+C_2^{-1})\,\epsilon=-\tfrac12\,\epsilon$, and the $N_D$ massless cones together with $C_{\mathrm{UV}}$ give $f_3$ the resistivity $[\pi N_D/8\,\mathbb 1+C_{\mathrm{UV}}\epsilon]^{-1}$, which yields Eq.~\eqref{eq:res:criticalRhoTensor}. Away from the critical point, Eq.~\eqref{eq:res:DiracSmallZ} gives the dielectric response of the gapped cones, $\alpha_3\simeq N_D/(6|m|)$, which determines the Hall resistivity $\rho_H\simeq-2$ close to the transition into the SX and the stiffness $\rho_s\simeq8|m|$ close to the transition into the SC.

\textit{Dirac mass.---}To place the lattice results on the axis of the Dirac mass, we fit the $\mathbf q=0$ conductivity of $f_3$, computed on the lattice, to $N_D$ cones, Eq.~\eqref{eq:res:DiracSigma}, plus a smooth remainder $-\ii\alpha_3^{\mathrm{UV}}z\,\mathbb 1+(C_{\mathrm{UV}}+c_3^{\mathrm{UV}}z^2)\epsilon$. The mass obtained in this way is linear in $\phi_c-\phi_3$ up to a small quadratic correction, and it is the mass $m$ used throughout the paper.

\textit{Beyond Gaussian order.---}The critical values of Eqs.~\eqref{eq:res:criticalValuesSX} and~\eqref{eq:res:criticalValuesSC} follow from free Dirac fermions combined with the Ioffe--Larkin rule, i.e., from the Gaussian theory of the internal gauge fields, which is also the level of our lattice calculation. The critical points themselves are described by interacting conformal field theories of Dirac fermions coupled to dynamical $U(1)$ gauge fields with Chern--Simons terms~\cite{Chen1993,Lee2018}, whose fluctuations renormalize the universal conductivities. Controlled estimates of these corrections exist only in expansions, e.g., in $1/N_D$~\cite{Chen1993,Lee2018}, which are not controlled for $N_D=1$ and $3$. The comparison with our lattice calculation therefore tests the lattice framework against the continuum theory at the same level of approximation, rather than establishing the exact critical values.

\section{Intra-cell Gauge Modes}
\label{app:gaugemodes}

\begin{figure*}[t]
    \centering
    \includegraphics[width=\textwidth]{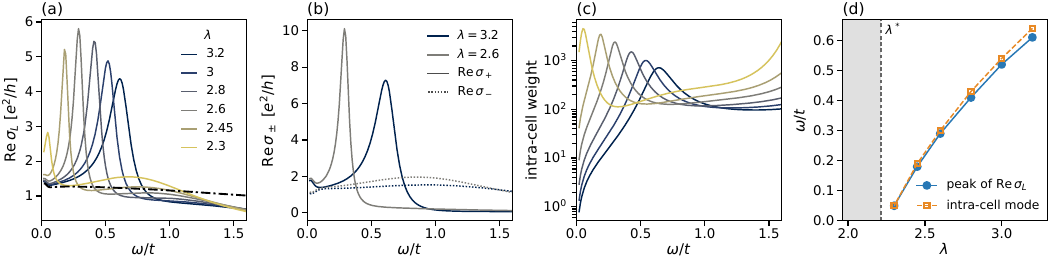}
    \caption{{\bf Resonance of the critical conductivity at the transition into the superconductor} versus a constant spectator amplitude $\lambda$ ($\phi_3=\phi_c$, $L=960$, $\eta=0.03\,t$, $\beta t=1000$). (a) $\operatorname{Re}\sigma_L(\omega)$: the peak softens with decreasing $\lambda$ and is absent in the Cartesian composition (dash-dotted). (b) Dissipative parts of $\sigma_\pm=\sigma_L\mp\ii\sigma_H$ (solid: $\sigma_+$, dotted: $\sigma_-$): the resonance appears in one circular polarization only. (c) Spectral weight of the gauge-field propagator in the intra-cell configurations at $\mathbf q=0$ (intra-cell weight). (d) The peak of $\operatorname{Re}\sigma_L$ and the lowest intra-cell mode coincide and vanish at $\lambda^*$, below which (shaded) the mean-field state is unstable.}
    \label{fig:resonance_lambda}
\end{figure*}

In Secs.~\ref{sec:FCI-SX} and~\ref{sec:FCI-SC}, several features of the response were attributed to the intra-cell configurations of the internal gauge fields. Here we isolate them by comparing the full composition in bond space (Bond space decomposition) with a composition in which the internal gauge fields are smooth (Cartesian decomposition).

\textit{Smooth and intra-cell configurations.---}A smooth field enters the lattice only through the Peierls embedding, $\vartheta=E(\mathbf q)A$, Eq.~\eqref{eq:ExplicitSourceEmbedding}. The smooth configurations of an internal gauge field are therefore the bond-space vectors spanned by the columns of $E(\mathbf q)$. In the gauge-fixed bond space, these span a two-dimensional subspace, the temporal component and the transverse vector potential. The intra-cell configurations are the four directions orthogonal to it. They change the bond phases without changing the field that a smooth probe would see, i.e., they redistribute the flux among the triangles of the unit cell without changing its average. The Cartesian composition restricts both internal fields to the span of $E(\mathbf q)$ and composes the projected parton kernels with the Ioffe--Larkin rule. At $\mathbf q=0$, it reduces to the addition of the Cartesian resistivities of the partons, i.e., to the continuum Ioffe--Larkin rule of Appendix~\ref{app:continuum}. In the SX, the restriction is applied to every harmonic $\mathbf q+\mathbf G$ of the reduced zone. Since both compositions use the same parton kernels, every difference between them is due to the intra-cell configurations.

\textit{Gauge modes.---}The collective modes of the internal gauge fields are the poles of their propagator at fixed probe, i.e., of the inverse of the Gaussian kernel $H$, Eq.~\eqref{eq:GaugeHessian}, continued to real frequencies. Projecting this propagator onto the intra-cell configurations, i.e., onto the complement of the span of $E(\mathbf q)$, singles out the modes in which these configurations take part. Close to $\Gamma$, the lowest such mode consists almost entirely of loop fluxes on the next-nearest-neighbor bonds, which carry no net flux per unit cell and cannot be produced by a smooth field. At finite momentum, the modes generally mix smooth and intra-cell configurations.

\textit{Comparison of the two compositions.---}Figure~\ref{fig:gaugemodes} compares the spectral functions of the two compositions at the points of Figs.~\ref{fig:FCI-SX_spectra} and~\ref{fig:FCI-SC_spectra}. On both cuts, the broad particle--hole continua of the partons, the magnetoroton-like minimum at $K$, the critical continua and the Goldstone mode of the SC appear in both compositions. They are therefore properties of the smooth internal gauge fields, and the intra-cell configurations only shift them slightly, e.g., they lower the minimum at $K$ in the FCI towards the SX. The weak, sharp branches below the continua, in contrast, appear only in bond space and coincide with the poles of the intra-cell part of the gauge propagator. They hardly disperse, do not move with the residual interaction, and change little across the transitions, as expected for modes of the internal gauge fields, whose energy is set by the stiffness of all partons rather than by the critical cone. Near $\Gamma$, the Cartesian composition retains only the particle--hole threshold of $f_3$, which lies above these branches.

\textit{Resonance at the critical point.---}Figure~\ref{fig:resonance_lambda} follows the resonance of the critical conductivity [Fig.~\ref{fig:FCI-SC_transport}(e,f)] as a function of a constant spectator amplitude $\lambda$ at $\phi_c^{\mathrm{SC}}$. The resonance appears in only one circular polarization, and for every $\lambda$, its frequency coincides with the lowest intra-cell gauge mode at $\mathbf q=0$. With decreasing $\lambda$, i.e., softer spectators, it moves down approximately linearly and reaches zero close to the amplitude $\lambda^*$ below which the static kernel $H$ has a negative eigenvalue and the mean-field state is unstable (Appendix~\ref{app:stability}). The Cartesian composition shows no resonance for any $\lambda$. The resonance is therefore the $\mathbf q=0$ intra-cell mode of the internal gauge fields, and its softening is the dynamical precursor of the instability that our tuning path avoids.

\textit{Superfluid stiffness.---}In the Cartesian composition, the stiffness agrees with the continuum theory with coefficients fitted to the parton kernels (Appendix~\ref{app:continuum}), whereas the full calculation lies below it (not shown). The additional reduction of $\rho_s$ below $8|m|$ in Fig.~\ref{fig:FCI-SC_stiffness}(b) is therefore due to the intra-cell configurations.

\bibliography{library}

\end{document}